\documentclass[12pt]{iopjournal}
\usepackage{lmodern,amsmath,amssymb,tikz}
\hypersetup{
  allcolors=blue!50!black,
  pdftitle={Measurable effects of the Stratton vector and identifiability of its axis in coherent light},
  pdfauthor={Zhi-Juan Hu and Chun-Fang Li}
}
\fancyhfoffset[L]{0pt}
\definecolor{firstscan}{HTML}{18536D}
\definecolor{secondscan}{HTML}{9B472B}
\newcommand{\nvec}{\mathbf n}
\newcommand{\Iv}{\mathbf I}
\newcommand{\Is}{\mathbf I_{\rm s}}
\newcommand{\Fv}{\mathbf F}
\newcommand{\Ev}{\mathbf E}
\newcommand{\uv}{\mathbf u}
\newcommand{\vv}{\mathbf v}
\newcommand{\pol}{\boldsymbol\epsilon}
\newcommand{\ex}{\mathbf e_x}
\newcommand{\ey}{\mathbf e_y}
\newcommand{\ez}{\mathbf e_z}
\newcommand{\jj}{\widetilde a}
\newcommand{\dd}{\mathrm d}

\begin{document}
\noindent\textsc{Research Paper}\par\medskip
\title{Measurable effects of the Stratton vector and identifiability of its axis in coherent light}
\author{Zhi-Juan Hu\textsuperscript{1} and Chun-Fang Li\textsuperscript{2,*}}\par
\affil{\textsuperscript{1}Department of Physics, Shanghai Normal University, 100 Guilin Road, Shanghai 200233, China}\par
\affil{\textsuperscript{2}Department of Physics, Shanghai University, 99 Shangda Road, Shanghai 200444, China}\par
\affil{\textsuperscript{*}Author to whom any correspondence should be addressed.}\par
\email{\href{mailto:huzhijuan@shnu.edu.cn}{huzhijuan@shnu.edu.cn} (Zhi-Juan Hu)\quad
\href{mailto:cfli@shu.edu.cn}{cfli@shu.edu.cn} (Chun-Fang Li, corresponding author)}\par\smallskip
\noindent\keywords{Stratton vector, Jones calculus, Berry gauge, polarization, coherent interference, fringe visibility}\par

\begin{abstract}
In the Fourier representation of a free electromagnetic field, a
constant Stratton vector relates local transverse Jones frames to
laboratory polarization. If the plane-wave components share a Jones
ray, the normalized coherency matrix of the axial electric and
magnetic components identifies it wherever the axial signal is nonzero.
For a fixed laboratory field, changing the Stratton vector is
compensated by a change of Jones components and gives a Berry gauge
transformation in each helicity subspace. If the full
complex Jones function is held fixed in the respective frames,
changing the vector can shift the relative phase of two coherent
waves of the same helicity. A phase scan with an independently
calibrated reference would read out the difference between the signed
rotations of the vector's transverse projections for the two waves
at known helicity. In our ideal example, at the same applied phase,
the complex axial amplitudes along the respective vectors are equal.
The fringes shift by a quarter period, with the
direction reversing with helicity. In a four-beam example, two
nonparallel polarization lines identify a unique candidate for the
common unoriented axis. The other two beams would independently test
the predicted fringe visibility of $1/3$ for equal intensities,
full mutual coherence, and isotropic electric point detection. This test probes
the magnitude of the laboratory polarization overlap. Separate
polarimetry tests whether each remaining beam obeys the common-axis
preparation rule.
\end{abstract}

\section{Introduction}

For a monochromatic plane wave, the Jones vector gives the two complex
components of the electric amplitude along a chosen pair of transverse
axes. Noncollinear wave vectors have different transverse planes.
The Fourier integral adds the plane-wave electric amplitudes in a
common laboratory frame, each with its propagation phase. To reconstruct
the field from its Jones function, we must therefore specify the
orientation of each local transverse frame in the laboratory.
We use a single real unit vector $\Iv$ fixed in the laboratory, called
the \emph{Stratton vector}, to relate the orientations of these frames.
At each direction where the transverse projection of $\Iv$ is nonzero,
we take the first transverse unit vector to point opposite to this
projection. The second completes a right-handed triad with the first
and the propagation direction.
If a source changes the Stratton vector while keeping the full complex
Jones function fixed in the respective frames, what change can be
measured by interference? In a separate preparation with linearly
polarized beams, under what conditions do two measured polarization
lines identify a unique candidate for the common unoriented axis
spanned by $\Iv$, and how can two further beams test the fringe
visibility predicted from it?

In 1941 Stratton constructed a vector wave function by taking the curl
of a scalar Helmholtz solution multiplied by a fixed unit vector
$\Iv$~\cite{Stratton}. For each wave vector $\mathbf k$ nonparallel
to $\Iv$, the curl selects the polarization line along
$\mathbf k\times\Iv$. In 2008 Li used $\Iv$ to construct a $3\times2$
matrix whose columns are two orthonormal transverse vectors, one along
this same line. The matrix maps the Jones vector of each plane wave
to its laboratory electric amplitude. As Li explained in 2020, the
name \emph{Stratton vector} acknowledges the role of $\Iv$ in
Stratton's curl construction~\cite{Li2020}. Using the mapping matrix,
Li showed how beams with the same normalized Jones vector in their
respective transverse frames can have different electric fields in
the laboratory. For an elliptically polarized angular
spectrum with an azimuthally symmetric scalar amplitude, Li calculated
how the transverse displacement of the beam centroid depends on the
angle between $\Iv$ and the propagation axis~\cite{Li2008}. He
subsequently used a refraction model to interpret the transverse
displacement reported by Hosten and Kwiat~\cite{HostenKwiat} as
evidence for a tilted symmetry axis of the transmitted
beam~\cite{Li2009}. Li also distinguished a change of
frame for a given field from a change of $\Iv$ at fixed Jones
function. For the latter operation he derived the helicity-dependent
phase factor~\cite{Li2017}. In a four-plane-wave calculation You,
Shen, and Li showed that two choices of $\Iv$ can give distinct energy
flow distributions~\cite{You2026}.

Since the Stratton vector $\Iv$ is the same for all propagation
directions, projection on $\Iv$ commutes with coherent superposition
for any Jones function. Suppose now that the local Jones vectors
share the ray spanned by $\xi$. The column
$(-\Iv\cdot\Ev,c\,\Iv\cdot\mathbf B)^{\mathsf T}$ is then
proportional to $\xi$, since each plane wave contributes a scalar
multiple of $\xi$. Wherever this column is nonzero, the range of
its normalized coherency matrix is the common Jones ray.
A measurement at one point cannot establish the assumption itself.
Nor does the matrix give the relative spectral phases, since the
factor of proportionality drops out upon normalization. Since the
transverse frames depend on the direction of propagation, the same
Jones vector may describe different polarizations with respect to
the laboratory reference frame. For a given field the Jones components
compensate the rotation of the frames by an inverse rotation.
Consider now two coherent waves of the same helicity $\sigma$ with
fixed wave vectors. Let $\Iv$ be changed to $\Iv'$ with the full
complex Jones function, including the spectral phases, kept fixed
in the respective frames. Denote by
$\chi_j$ the signed angle from the transverse projection of $\Iv$
to that of $\Iv'$ for beam~$j$. The $j$th wave acquires the phase
$-\sigma\chi_j$. For nonzero polarization overlap the phase of the
interference coefficient thus changes by $-\sigma(\chi_2-\chi_1)$.
With an independently
established common zero for the phase added to beam~2, the scan
maximum at a fixed point would shift by $+\sigma(\chi_2-\chi_1)$.
In our example two linearly polarized reference waves in the same
arms can be so chosen that their polarization overlap is $+1/\sqrt2$
in both preparations. At fixed relative input phase their maximum
would furnish this zero if the paths and plates introduce the same
differential phase for signal and reference. At the same applied phase, the
ideal calculation gives equal complex axial amplitudes along the
respective Stratton vectors before normalization and a quarter-period
fringe shift. The scan zero calibrates the differential arm phase.
Verifying the equality requires an optical reference coherent across
the two preparations to fix their overall phase difference.

For the Jones ray spanned by $(0,1)^{\mathsf T}$, each beam is linearly
polarized with zero electric component along $\Iv$. Since nonzero axial
components can cancel at a point, we propose measuring the polarization
lines of beams 1 and 2 separately. If the lines are nonparallel, their
common normal is the unique candidate for the common unoriented Stratton
axis, provided it is nonparallel to all four wave vectors. The first two
lines are perpendicular to it by construction. From the fixed axis and
the directions of beams 3 and 4 we predict their signed polarization
overlap. Its magnitude and their measured intensity ratio give the
predicted visibility. A scan of beams 3 and 4 alone would independently
test this prediction. After calibration of mutual coherence and detector
response, visibility tests only the overlap magnitude. Separate
polarimetry on beams 3 and 4 would test whether each line is
perpendicular to the fixed axis. Finally we relate the preparation constraint to
two uses of a known axis, in constructing transverse-electric modes
and in calculating the incident intensity pattern compared with the
measured silicon surface morphology in four-beam lithography.

\section{Physical meaning of the Stratton vector in the Fourier representation}
\label{sec:fourier}

\subsection{The Fourier integral and the introduction of the Stratton vector}
\label{sec:fourier-basis}

We work in a fixed right-handed Cartesian laboratory frame. Let
$\operatorname{Re}[\Ev(\mathbf r)e^{-i\omega t}]$ be the real electric
field in source-free vacuum, with $\omega>0$. The electric phasor
$\Ev(\mathbf r)$ satisfies the Helmholtz equation
$(\nabla^2+k^2)\Ev=0$, where $k=\omega/c$. Substitution of
$e^{i\mathbf k\cdot\mathbf r}$ into this equation gives
$|\mathbf k|=k$ for a propagating component. Its wave vector can
therefore be written as $k\nvec$, where $|\nvec|=1$. Gauss's law
$\nabla\cdot\Ev=0$ requires $ik\nvec\cdot\Fv(\nvec)=0$ for that
component. The angular-spectrum representation and its constraint are
thus
\begin{equation}
 \Ev(\mathbf r)=\int_{\mathcal D}\Fv(\nvec)
             e^{ik\nvec\cdot\mathbf r}\,\dd\Omega,\qquad
 \nvec\cdot\Fv(\nvec)=0 .
 \label{eq:fourier}
\end{equation}
Here $\mathcal D$ is the set of occupied propagation directions,
$\dd\Omega$ is solid angle, and $\Fv$ is the electric amplitude per
unit solid angle. For a discrete spectrum the integral becomes a sum
with complex vector weights $\Fv_j$. With the adopted time dependence,
Faraday's law reads $\nabla\times\Ev=i\omega\mathbf B$. The magnetic
induction amplitude of each wave is consequently
$(k/\omega)\nvec\times\Fv$. It suffices to reconstruct the electric
spectrum to specify both fields.

For a single plane wave, the Jones vector gives the complex components
of the electric amplitude along two chosen transverse axes. Its
normalized Stokes parameters, obtained from the Pauli matrices, specify
a point on the Poincar\'e sphere relative to these axes. In
Eq.~\eqref{eq:fourier}, transversality selects a plane at each $\nvec$
and leaves the choice of an orthonormal pair in that plane free.
Noncollinear wave vectors have different transverse planes. To specify
the transverse axes for all the plane waves by one rule, we introduce
a constant real unit vector $\Iv$ in the laboratory, called the
Stratton vector. It is independent of both $\nvec$ and $\mathbf r$. With
$d_{\Iv}(\nvec)=|\Iv\times\nvec|
=\sqrt{1-(\Iv\cdot\nvec)^2}$, define
\begin{equation}
 \vv_{\Iv}(\nvec)=\frac{\Iv\times\nvec}{d_{\Iv}(\nvec)},\qquad
 \uv_{\Iv}(\nvec)=\vv_{\Iv}(\nvec)\times\nvec
 =-\frac{\Iv-(\Iv\cdot\nvec)\nvec}{d_{\Iv}(\nvec)} .
 \label{eq:axes}
\end{equation}
The last equality follows by expanding $(\Iv\times\nvec)\times\nvec$.
Thus $\uv_{\Iv}$ points opposite to the projection of $\Iv$ on the
transverse plane, and $\uv_{\Iv}\times\vv_{\Iv}=\nvec$ fixes the
orientation of the pair. We call a direction regular for $\Iv$ when
$d_{\Iv}(\nvec)>0$. At either pole $\nvec=\pm\Iv$ this rule cannot
select a transverse axis. We compare frames on common regular
directions throughout. In a discrete preparation every populated ray
must pass this check.

Form the matrix $m_{\Iv}$ by placing the two real unit vectors side by
side. The Gram matrix of its columns is the identity $\mathbf{1}_2$.
Their two outer products sum to the projector onto the transverse
plane, since adjoining $\nvec$ gives a complete orthonormal triad.
It follows that
\begin{equation}
 \begin{gathered}
 m_{\Iv}=(\,\uv_{\Iv}\ \ \vv_{\Iv}\,),\qquad
 m_{\Iv}^{\dagger}m_{\Iv}=\mathbf{1}_2,\qquad
 m_{\Iv}m_{\Iv}^{\dagger}=\mathbf{1}_3-\nvec\nvec^{\mathsf T},\\
 \jj_{\Iv}=m_{\Iv}^{\dagger}\Fv,\qquad
 \Fv=m_{\Iv}\jj_{\Iv}.
 \end{gathered}
 \label{eq:frame}
\end{equation}
The dagger denotes conjugate transpose. The projection
$m_{\Iv}^{\dagger}\Fv$ gives the Jones components relative to the
local transverse frame. Conversely, $m_{\Iv}\jj_{\Iv}$ reconstructs
the laboratory electric amplitude because the transverse projector
acts as the identity on $\Fv$.
For the coherent sum in Eq.~\eqref{eq:fourier} we retain the moduli
and phases of both components, referred to the same laboratory origin
for all modes.
Thus, multiplying a column by $e^{i\beta(\nvec)}$ changes the
prescribed Jones data even though it leaves the polarization ellipse
of the mode unchanged. This is the meaning of the \emph{full complex
Jones function} in what follows.

In Eq.~\eqref{eq:frame} the two Jones components are obtained by
resolving the electric amplitude along two mutually perpendicular axes.
Can we also obtain both components by resolving the electric and
magnetic amplitudes along the same laboratory direction $\Iv$?
To answer this question, write $\jj_{\Iv}=(a_u,a_v)^{\mathsf T}$ and denote the
magnetic induction amplitude per unit solid angle by $\mathbf B_{\nvec}$.
Since $\nvec\times\uv_{\Iv}=\vv_{\Iv}$ and
$\nvec\times\vv_{\Iv}=-\uv_{\Iv}$, Eq.~\eqref{eq:frame} and Faraday's
law give
\[
 \Fv=a_u\uv_{\Iv}+a_v\vv_{\Iv},\qquad
 c\mathbf B_{\nvec}=\nvec\times\Fv=a_u\vv_{\Iv}-a_v\uv_{\Iv}.
\]
The factor $c$ puts the two amplitudes in the same units.
It follows from Eq.~\eqref{eq:axes} that
$\Iv=(\Iv\cdot\nvec)\nvec-d_{\Iv}\uv_{\Iv}$, so that
$\Iv\cdot\uv_{\Iv}=-d_{\Iv}$ and $\Iv\cdot\vv_{\Iv}=0$.
We thus have at each regular direction
\begin{equation}
 \begin{pmatrix}
 -\Iv\cdot\Fv(\nvec)\\ c\Iv\cdot\mathbf B_{\nvec}
 \end{pmatrix}
 =d_{\Iv}(\nvec)\begin{pmatrix}a_u\\a_v\end{pmatrix}
 =d_{\Iv}(\nvec)\jj_{\Iv}(\nvec).
 \label{eq:axialmode}
\end{equation}
Thus the two projections, with the sign of the electric projection
reversed, give the two Jones components apart from the common factor
$d_{\Iv}(\nvec)$.

Since the Stratton vector $\Iv$ is independent of $\nvec$, we can
project the fields on $\Iv$ either before or after the coherent
superposition in Eq.~\eqref{eq:fourier}. Making use of
Eq.~\eqref{eq:axialmode}, we obtain
\begin{equation}
 \begin{aligned}
 Y_{\Iv}(\mathbf r)
 &\equiv\begin{pmatrix}
 -\Iv\cdot\Ev(\mathbf r)\\ c\Iv\cdot\mathbf B(\mathbf r)
 \end{pmatrix}
 =\int_{\mathcal D}\begin{pmatrix}
 -\Iv\cdot\Fv(\nvec)\\ c\Iv\cdot\mathbf B_{\nvec}
 \end{pmatrix}e^{ik\nvec\cdot\mathbf r}\,\dd\Omega\\
 &=\int_{\mathcal D}d_{\Iv}(\nvec)\jj_{\Iv}(\nvec)
                  e^{ik\nvec\cdot\mathbf r}\,\dd\Omega .
 \end{aligned}
 \label{eq:axialfourier}
\end{equation}
Equation~\eqref{eq:axialfourier} holds for an arbitrary Jones function.
The length $d_{\Iv}(\nvec)$ of the transverse projection of $\Iv$
generally varies with $\nvec$ and remains under the integral.
If the direction of projection itself varied from wave to wave, the
sum would in general no longer give the components of the resultant
fields along a single laboratory direction.

Suppose now that in the transverse frames specified by $\Iv$ the
Jones vectors of all the plane waves span one and the same complex
line, or Jones ray. We can then write
\[
 \jj_{\Iv}(\nvec)=f(\nvec)\xi,\qquad \xi^\dagger\xi=1,
\]
where the complex weight $f(\nvec)$ includes the spectral phase.
On this assumption the normalized column $\xi$ can be chosen
independently of $\nvec$ and taken outside the integral in
Eq.~\eqref{eq:axialfourier}. We thus obtain
\begin{equation}
 \begin{aligned}
 Y_{\Iv}(\mathbf r)&=\Phi_{\Iv,f}(\mathbf r)\,\xi,\\
 \Phi_{\Iv,f}(\mathbf r)
 &=\int_{\mathcal D}d_{\Iv}(\nvec)f(\nvec)
                e^{ik\nvec\cdot\mathbf r}\,\dd\Omega .
 \end{aligned}
 \label{eq:axialfactor}
\end{equation}
For four plane waves with a common Jones vector, the same factorization
follows by projecting the electric and magnetic fields in Eqs.~(13)
and (14) of You \emph{et al.}~\cite{You2026} along $\Iv$.

It is seen from Eq.~\eqref{eq:axialfactor} that the spatial dependence
of the two axial components is contained in the same scalar amplitude.
Wherever $\Phi_{\Iv,f}(\mathbf r)\ne0$, their normalized coherency
matrix is therefore
\begin{equation}
 \mathcal J_{\Iv}(\mathbf r)
 =\frac{Y_{\Iv}Y_{\Iv}^\dagger}{Y_{\Iv}^\dagger Y_{\Iv}}
 =\frac{|\Phi_{\Iv,f}|^2\,\xi\xi^\dagger}
        {|\Phi_{\Iv,f}|^2\,\xi^\dagger\xi}
 =\xi\xi^\dagger .
 \label{eq:axialcoherency}
\end{equation}
It follows from Eq.~\eqref{eq:axialcoherency} that if the plane waves
are known to share a Jones ray in the frames specified by $\Iv$, the
range of $\mathcal J_{\Iv}$ at any such point identifies that ray.
Indeed, the diagonal entries give $|\xi_1|^2$ and $|\xi_2|^2$, and the complex
cross correlation in the upper off-diagonal entry gives
$\xi_1\xi_2^*$. When both components are nonzero, its argument gives
their relative phase. These data determine $\xi$ up to an overall
phase. If either component vanishes, the diagonal entries alone
identify the ray. A measurement at one point cannot establish that
all the waves share a Jones ray, since every nonzero column
$Y_{\Iv}$ gives a matrix of rank one upon normalization.

The relative phases of different plane waves enter the two axial
components through the same scalar amplitude $\Phi_{\Iv,f}$.
Replacing $f(\nvec)$ by $e^{i\beta(\nvec)}f(\nvec)$ can change the
spatial distribution of this amplitude and the positions of its
zeros. Wherever the amplitude is nonzero for both spectra, its
modulus squared cancels in the normalization and both matrices
reduce to $\xi\xi^\dagger$. The normalized matrix alone therefore
cannot recover the relative spectral phases.

Does $|\Phi_{\Iv,f}|^2$ itself give the interference intensity of the
laboratory electric field? Since $\xi^\dagger\xi=1$, it follows from
Eq.~\eqref{eq:axialfactor} that
\[
 |\Phi_{\Iv,f}|^2=Y_{\Iv}^\dagger Y_{\Iv}
 =|\Iv\cdot\Ev|^2+c^2|\Iv\cdot\mathbf B|^2 .
\]
An ideal isotropic electric point detector responds to the cycle
average of the squared real electric field, which is proportional
to $\Ev^\dagger\Ev$.

To compare the cross terms, consider a discrete spectrum with Jones
columns $f_j\xi$ and put $d_j=d_{\Iv}(\nvec_j)$ and
$m_j=m_{\Iv}(\nvec_j)$. By Eq.~\eqref{eq:axialfactor}, wave $j$
contributes the amplitude $d_jf_j\xi$ to $Y_{\Iv}$. By
Eq.~\eqref{eq:frame}, its laboratory electric amplitude is
$\Fv_j=f_jm_j\xi$. Taking the squared norms of the two coherent sums,
we obtain
\[
 \begin{aligned}
 |\Phi_{\Iv,f}|^2
 &=\sum_{i,j} f_i^*f_j\,d_i d_j\,
   e^{ik(\nvec_j-\nvec_i)\cdot\mathbf r},\\
 \Ev^\dagger\Ev
 &=\sum_{i,j} f_i^*f_j\,\xi^\dagger m_i^\dagger m_j\xi\,
   e^{ik(\nvec_j-\nvec_i)\cdot\mathbf r}.
 \end{aligned}
\]
For $i\ne j$, the factor $d_i d_j$ in the first sum is positive
at regular directions and adds no phase to $f_i^*f_j$. In the
second sum the corresponding factor $\xi^\dagger m_i^\dagger m_j\xi$
is the polarization overlap of the laboratory unit vectors $m_i\xi$
and $m_j\xi$. The identity $m_j^\dagger m_j=\mathbf{1}_2$ in
Eq.~\eqref{eq:frame} applies at a single direction. At different
directions the overlap can be complex or vanish. Thus even for a
common Jones ray, $|\Phi_{\Iv,f}|^2$ generally differs from
$\Ev^\dagger\Ev$.

For two waves of the same helicity, changing $\Iv$ while keeping
the full complex Jones function fixed in the respective frames can
change the phase of a nonzero polarization overlap.
Section~\ref{sec:helicity} shows how a common phase reference allows
us to infer this change from the fringe displacement. In the
four-beam example of section~\ref{sec:axis}, all four waves are linearly
polarized. We infer the axis from the polarization lines of beams 1
and 2. With this axis fixed, the propagation directions of beams 3
and 4 determine the predicted magnitude of their polarization overlap.
For full mutual coherence and a known intensity ratio, the fringe
visibility of these two beams alone would independently test this
prediction.

\subsection{The Stratton vector as a gauge choice for a given field}
\label{sec:passive}

Take a second constant real unit vector $\Iv'$ and construct its pair
by Eq.~\eqref{eq:axes}. At a fixed regular $\nvec$ the two ordered
pairs span the same plane and have the same orientation. Let
$\chi=\chi(\nvec)$ be the angle from $\uv_{\Iv}$ to $\uv_{\Iv'}$,
positive by the right-hand rule about $+\nvec$. The coordinates of
$\uv_{\Iv'}$ in the first pair are $(\cos\chi,\sin\chi)$. Since
$\vv_{\Iv'}=\nvec\times\uv_{\Iv'}$, its coordinates are
$(-\sin\chi,\cos\chi)$. Putting the two columns together gives the
frame transformation
\begin{equation}
 m_{\Iv'}(\nvec)=m_{\Iv}(\nvec)R[\chi(\nvec)],\qquad
 R(\chi)=\begin{pmatrix}
 \cos\chi&-\sin\chi\\ \sin\chi&\cos\chi
 \end{pmatrix}.
 \label{eq:framechange}
\end{equation}

The angle can be computed directly from the two constant laboratory
vectors. Put $\mathbf p=\Iv-(\Iv\cdot\nvec)\nvec$ and
$\mathbf p'=\Iv'-(\Iv'\cdot\nvec)\nvec$. Their lengths are $d_{\Iv}$
and $d_{\Iv'}$, respectively. Equation~\eqref{eq:axes} shows that
both $\uv$ axes are negatives of the corresponding normalized
projections, so the same angle takes $\mathbf p$ into the direction
of $\mathbf p'$. The ordinary dot product gives
$\mathbf p\cdot\mathbf p'=\Iv\cdot\Iv'-
(\Iv\cdot\nvec)(\Iv'\cdot\nvec)$. To fix the sense of rotation take
the component of $\mathbf p\times\mathbf p'$ along $\nvec$.
Terms containing a cross product with $\nvec$ have zero component
along $\nvec$, leaving $\nvec\cdot(\Iv\times\Iv')$. Hence
\begin{equation}
 \begin{aligned}
 \cos\chi(\nvec)&=\frac{\mathbf p\cdot\mathbf p'}{d_{\Iv}d_{\Iv'}}
 =\frac{\Iv\cdot\Iv'-(\Iv\cdot\nvec)(\Iv'\cdot\nvec)}
 {d_{\Iv}d_{\Iv'}},\\
 \sin\chi(\nvec)&=\frac{\nvec\cdot(\mathbf p\times\mathbf p')}{d_{\Iv}d_{\Iv'}}
 =\frac{\nvec\cdot(\Iv\times\Iv')}{d_{\Iv}d_{\Iv'}} .
 \end{aligned}
 \label{eq:transition}
\end{equation}
Together the sine and cosine determine $\chi$ modulo $2\pi$.
For a single plane wave, set $\widehat{\mathbf p}=\mathbf p/d_{\Iv}$
at its regular direction $\nvec$. Equation~\eqref{eq:axes} gives
$\uv_{\Iv}=-\widehat{\mathbf p}$ and
$\vv_{\Iv}=\widehat{\mathbf p}\times\nvec$. Replacing $\Iv$ by
the transverse unit vector $\widehat{\mathbf p}$ therefore gives
exactly the same ordered frame. One azimuth suffices to specify this
frame~\cite{Li2008}. If $\alpha_{\Iv}$ and $\alpha_{\Iv'}$ are the
azimuths of the two transverse representatives, measured from the
same transverse reference direction by the right-hand rule about
$+\nvec$, then Eq.~\eqref{eq:transition} gives
$\chi=\alpha_{\Iv'}-\alpha_{\Iv}$ modulo $2\pi$. For more than one
propagation direction, the transverse representative depends on
$\nvec$. The same two laboratory vectors can then give different
rotation angles on different rays.

Equation~\eqref{eq:transition} also shows the restriction imposed by a
common $\Iv'$. On a sufficiently small regular patch, any smooth
orthonormal transverse frame with the same orientation can be written
$m_{\rm loc}(\nvec)=m_{\Iv}(\nvec)R[\zeta(\nvec)]$ for a smooth angle
$\zeta$. For example, one can choose $\zeta$ to vanish
on an open part of the patch and to vary elsewhere. If a constant
$\Iv'$ produced this frame, the sine in Eq.~\eqref{eq:transition}
would require $\Iv\times\Iv'$ to be perpendicular to every direction
in that open set. No nonzero vector has this property, since its
perpendicular unit directions form only a great circle. Thus
$\Iv'=\pm\Iv$. The positive cosine on the open set selects
$\Iv'=\Iv$, which gives $\chi=0$ everywhere on the patch. The local
frame freedom is therefore larger than the set of frame changes
generated by two constant Stratton vectors.

Now suppose that the laboratory phasor $\Ev(\mathbf r)$ is specified
at every position. By uniqueness of its Fourier spectrum,
$\Fv(\nvec)$ is then specified in both magnitude and phase on its
support. We leave the laboratory axes, the position origin, and the
measurement apparatus fixed. Changing $\Iv$ to $\Iv'$ in the description
of this field means projecting \emph{the same} $\Fv$ onto the new
columns. From Eqs.~\eqref{eq:frame} and \eqref{eq:framechange} we obtain
\begin{equation}
 \begin{aligned}
 \jj_{\Iv'}&=m_{\Iv'}^\dagger\Fv
       =R^{\mathsf T}(\chi)m_{\Iv}^\dagger\Fv
       =R(-\chi)\jj_{\Iv},\\
 m_{\Iv'}\jj_{\Iv'}&=m_{\Iv}R(\chi)R(-\chi)\jj_{\Iv}
       =m_{\Iv}\jj_{\Iv}=\Fv .
 \end{aligned}
 \label{eq:passive}
\end{equation}
Inserting the second line into Eq.~\eqref{eq:fourier} recovers the same
electric field for every $\mathbf r$. Faraday's law then gives the same
magnetic field as well.

The change of transverse frame in Eq.~\eqref{eq:passive} thus leaves
the electric and magnetic field components along any fixed laboratory
direction unchanged. In particular, if we retain $\Iv$ as the direction
of projection when we pass from $m_{\Iv}$ to $m_{\Iv'}$, both entries
of $Y_{\Iv}$ remain unchanged, as does the normalized coherency matrix
$\mathcal J_{\Iv}$ wherever $Y_{\Iv}\ne0$. If we also change the
projection direction to $\Iv'$, the same fields can give different
components in $Y_{\Iv'}$, and $\mathcal J_{\Iv'}$ can differ from
$\mathcal J_{\Iv}$ where both are defined.

The physical role of the Stratton vector is to relate polarization
described in local transverse frames to the electric field in the
laboratory. At every regular propagation direction, the same $\Iv$
specifies the two transverse axes along which the Jones components
reconstruct $\Fv(\nvec)$. For a given laboratory field, changing
$\Iv$ is one way to exercise the gauge freedom to choose local
transverse frames in momentum space. The pair $\Iv,\Iv'$ fixes the
rotations at all directions through Eq.~\eqref{eq:transition}, and the
inverse rotation of the Jones components compensates each frame
rotation in Eq.~\eqref{eq:passive}. Inferring an axis from the field
requires a further restriction on the Jones components.

\subsection{Berry gauge transformations in the helicity basis}

To see how the change of frame in Eq.~\eqref{eq:passive} acts on each
helicity separately, we resolve the given field in a circular basis.
With our sign convention the helicity operator on transverse electric
amplitudes is $i\nvec\times$. It takes $\uv_{\Iv}$ into $i\vv_{\Iv}$
and $\vv_{\Iv}$ into $-i\uv_{\Iv}$. It follows that the normalized
Jones column $\widetilde c_\sigma$ and its laboratory image
$\pol_{\sigma,\Iv}$ for eigenvalue $\sigma=\pm1$ are
\begin{equation}
 \widetilde c_\sigma=\frac{(1,i\sigma)^{\mathsf T}}{\sqrt2},\qquad
 \pol_{\sigma,\Iv}=m_{\Iv}\widetilde c_\sigma
       =\frac{\uv_{\Iv}+i\sigma\vv_{\Iv}}{\sqrt2},\qquad
 i\nvec\times\pol_{\sigma,\Iv}=\sigma\pol_{\sigma,\Iv}.
 \label{eq:helicity}
\end{equation}
Multiplication by the matrix in Eq.~\eqref{eq:framechange} gives the
entries $(\cos\chi-i\sigma\sin\chi,\ \sin\chi+i\sigma\cos\chi)/\sqrt2$.
The second entry is $i\sigma$ times the first, which yields
\begin{equation}
 R(\chi)\widetilde c_\sigma=e^{-i\sigma\chi}\widetilde c_\sigma,\quad
 \pol_{\sigma,\Iv'}=e^{-i\sigma\chi}\pol_{\sigma,\Iv},\quad
 h_{\sigma,\Iv'}=e^{+i\sigma\chi}h_{\sigma,\Iv}.
 \label{eq:helicitybasis}
\end{equation}
The last equality follows by projecting the fixed $\Fv$ onto the
new unit vector, $h_{\sigma,\Iv'}=\pol_{\sigma,\Iv'}^\dagger\Fv$.
Consequently $h_{\sigma,\Iv'}\pol_{\sigma,\Iv'}
=h_{\sigma,\Iv}\pol_{\sigma,\Iv}$ for each helicity separately.

At each direction the complex line of eigenvectors in
Eq.~\eqref{eq:helicity} is fixed by transversality and helicity.
The freedom to select the phase of a normalized vector on that line
smoothly at neighboring directions is the freedom to choose a Berry gauge.
Each such choice gives a local expression for the Berry connection~\cite{Berry1984}.
To see how it changes here, let $\dd$
denote differentiation with respect to direction on a smooth patch of
the wave-vector sphere, and define the real connection one-form by
$\mathcal A_{\sigma,\Iv}=i\pol_{\sigma,\Iv}^\dagger\dd\pol_{\sigma,\Iv}$.
Reality follows from $\dd(\pol^\dagger\pol)=0$. Differentiating the
second equality in Eq.~\eqref{eq:helicitybasis}, including its phase,
gives
\begin{equation}
 \begin{aligned}
 \mathcal A_{\sigma,\Iv'}
 &=i\pol_{\sigma,\Iv}^\dagger e^{i\sigma\chi}
       \dd\!\left(e^{-i\sigma\chi}\pol_{\sigma,\Iv}\right)
 =\mathcal A_{\sigma,\Iv}+\sigma\,\dd\chi,\\
 \dd\mathcal A_{\sigma,\Iv'}&=\dd\mathcal A_{\sigma,\Iv}.
 \end{aligned}
 \label{eq:berrygauge}
\end{equation}
Changing the Stratton vector at fixed laboratory electric field is therefore
a Berry gauge transformation on each helicity line.
Hawton and Baylis described this Berry gauge freedom in terms of a
momentum-dependent rotation of the transverse frame~\cite{HawtonBaylis2001},
and in our construction the transverse projection of a single Stratton
vector fixes the frame at each regular propagation direction.
In Eq.~\eqref{eq:helicitybasis}
the change of phase of the basis vector is compensated by the opposite phase
of its coefficient. Equation~\eqref{eq:berrygauge} gives the resulting change
of the Berry connection and shows that its curvature is unchanged, since
$\dd^2\chi=0$ locally.

To evaluate this curvature on the sphere of propagation directions, choose
$\Iv=\ez$ and let $(\theta,\phi)$ be the spherical angles of $\nvec$. Away from
the poles Eq.~\eqref{eq:axes} gives $\uv_{\Iv}=\mathbf e_\theta$ and
$\vv_{\Iv}=\mathbf e_\phi$. Substituting Eq.~\eqref{eq:helicity} into
the connection and using
$\uv_{\Iv}\cdot\dd\vv_{\Iv}=-\vv_{\Iv}\cdot\dd\uv_{\Iv}$
from orthonormality gives
$i\pol_{\sigma,\Iv}^\dagger\dd\pol_{\sigma,\Iv}
=\sigma\vv_{\Iv}\cdot\dd\uv_{\Iv}$. Since
$\partial_\theta\mathbf e_\theta=-\nvec$ and
$\partial_\phi\mathbf e_\theta=\cos\theta\,\mathbf e_\phi$, this frame gives
\begin{equation}
 \mathcal A_{\sigma,\ez}=\sigma\cos\theta\,\dd\phi,\qquad
 \dd\mathcal A_{\sigma,\ez}
 =-\sigma\sin\theta\,\dd\theta\wedge\dd\phi .
 \label{eq:curvature}
\end{equation}
Equation~\eqref{eq:curvature} gives the curvature of the helicity connection
on the direction sphere as $-\sigma$ times the oriented solid-angle element
$\sin\theta\,\dd\theta\wedge\dd\phi$~\cite{PalmerducaQin2024}. The differentiation here compares local
frames as a function of direction. It does not assume that a wave has
been transported along a path.

\subsection{Measurable effects of the Stratton vector as a polarization structure parameter with the full complex Jones function held fixed}
\label{sec:active}

Now consider a source operated at two settings. The wave vectors and
the laboratory reference for phases are the same in both runs. In
the first run the source produces the prescribed numerical column
$\jj(\nvec)$ in the frame $m_{\Iv}(\nvec)$. In the second it produces
that same column, including its scalar spectral phase, in
$m_{\Iv'}(\nvec)$. A prime on a field amplitude labels the second
preparation. Using Eq.~\eqref{eq:frame} to reconstruct the two
electric amplitudes and Eq.~\eqref{eq:framechange} to relate the
two frames, we have
\begin{equation}
 \begin{aligned}
 \jj_{\Iv'}^{\,\prime}(\nvec)&=\jj_{\Iv}(\nvec)=\jj(\nvec),\\
 \Fv(\nvec)&=m_{\Iv}(\nvec)\jj(\nvec),\\
 \Fv'(\nvec)&=m_{\Iv'}(\nvec)\jj(\nvec)
             =m_{\Iv}(\nvec)R[\chi(\nvec)]\jj(\nvec).
 \end{aligned}
 \label{eq:active}
\end{equation}
To interpret the last line in laboratory space, write
$\Fv=a_u\uv_{\Iv}+a_v\vv_{\Iv}$. Then
$\nvec\times\Fv=a_u\vv_{\Iv}-a_v\uv_{\Iv}$. Expanding the matrix
product in Eq.~\eqref{eq:active} and collecting these two terms gives
\begin{equation}
 \Fv'=(a_u\cos\chi-a_v\sin\chi)\uv_{\Iv}
       +(a_u\sin\chi+a_v\cos\chi)\vv_{\Iv}
      =\cos\chi\,\Fv+\sin\chi\,\nvec\times\Fv .
 \label{eq:labrotation}
\end{equation}
Equations~\eqref{eq:passive} and \eqref{eq:labrotation} involve the same
angle $\chi(\nvec)$ of Eq.~\eqref{eq:transition}, measured about $+\nvec$
from the transverse projection of $\Iv$ to that of $\Iv'$. The three
directions $\Iv$, $\Iv'$, and $\nvec$ determine this angle independently
of the propagation factor $e^{ik\nvec\cdot\mathbf r}$.
In Eq.~\eqref{eq:passive} the laboratory field is fixed, and the inverse
rotation of the Jones components compensates the rotation of the frame.
The first line of Eq.~\eqref{eq:active} states the physical condition
imposed on the two preparations. The full complex Jones function is
the same in the respective frames, so that there is no compensating
rotation of the Jones components. Equation~\eqref{eq:labrotation}
then describes an actual rotation of the laboratory electric amplitude
about $+\nvec$ through $\chi(\nvec)$. The Stratton vector serves here as a
polarization structure parameter because a single change from $\Iv$ to
$\Iv'$ determines these rotations for all occupied directions.

The rotation acts on both the real and imaginary parts of the electric
amplitude and hence rotates a noncircular polarization ellipse. For
example, for one resolved mode with $\jj=(a_u,0)^{\mathsf T}$, a
fixed linear analyzer along $\uv_{\Iv}$ transmits an amplitude $a_u$
in the first run and $a_u\cos\chi$ in the second. The ratio of its
signals is $\cos^2\chi$ for $a_u\ne0$. Whenever $|\cos\chi|<1$, this
analyzer distinguishes the two preparations, even though the rotation
preserves the electric intensity of the incident mode.

How does this rotation manifest itself for a circularly polarized
plane wave? For a wave of helicity $\sigma$ we have
$\Fv=h\pol_{\sigma,\Iv}$. It follows from Eq.~\eqref{eq:helicity}
that $\nvec\times\Fv=-i\sigma\Fv$. Substituting this relation into
Eq.~\eqref{eq:labrotation}, we find
\[
 \Fv'=\cos\chi\,\Fv-i\sigma\sin\chi\,\Fv
     =(\cos\chi-i\sigma\sin\chi)\Fv
     =e^{-i\sigma\chi}\Fv .
\]
Thus a rotation of the electric amplitude through $\chi$ about the
direction of propagation gives rise to a phase change $-\sigma\chi$.

For a coherent superposition of plane waves, substituting the last
two lines of Eq.~\eqref{eq:active} into Eq.~\eqref{eq:fourier} gives
\begin{equation}
 \begin{aligned}
 \Ev(\mathbf r)&=\int_{\mathcal D}m_{\Iv}(\nvec)\jj(\nvec)
                       e^{ik\nvec\cdot\mathbf r}\,\dd\Omega,\\
 \Ev'(\mathbf r)&=\int_{\mathcal D}m_{\Iv}(\nvec)R[\chi(\nvec)]\jj(\nvec)
                       e^{ik\nvec\cdot\mathbf r}\,\dd\Omega .
 \end{aligned}
 \label{eq:general}
\end{equation}
Suppose now that all the plane waves have the same helicity $\sigma$,
so that $\jj(\nvec)=h(\nvec)\widetilde c_\sigma$. The first line of
Eq.~\eqref{eq:active} then requires
$h_{\sigma,\Iv'}^{\,\prime}(\nvec)=h_{\sigma,\Iv}(\nvec)=h(\nvec)$.
Substituting this Jones function into the second integral in
Eq.~\eqref{eq:general} and using the first equality in
Eq.~\eqref{eq:helicitybasis},
$R(\chi)\widetilde c_\sigma=e^{-i\sigma\chi}\widetilde c_\sigma$,
together with the definition of $\pol_{\sigma,\Iv}$ in
Eq.~\eqref{eq:helicity}, we obtain
\begin{equation}
 \Ev'(\mathbf r)=\int_{\mathcal D}
 h(\nvec)e^{-i\sigma\chi(\nvec)}\pol_{\sigma,\Iv}(\nvec)
 e^{ik\nvec\cdot\mathbf r}\,\dd\Omega .
 \label{eq:helicityintegral}
\end{equation}
Equation~\eqref{eq:helicityintegral} expresses the field of the second
preparation in the local frames $m_{\Iv}(\nvec)$ of the first.
In these frames the two helicity amplitudes are $h(\nvec)$ and
$h(\nvec)e^{-i\sigma\chi(\nvec)}$, respectively. The third equality in
Eq.~\eqref{eq:helicitybasis} relates the coefficients of one and the
same laboratory electric amplitude in two different frames. It cannot
therefore be used directly to compare the two preparations. Applied
to $\Fv'$ alone, it gives
$h_{\sigma,\Iv'}^{\,\prime}=e^{+i\sigma\chi}h_{\sigma,\Iv}^{\,\prime}$,
in agreement with Eq.~\eqref{eq:helicityintegral}.

Projection along the respective Stratton vectors gives
$Y_{\Iv}=\Phi_{\Iv,h}\widetilde c_\sigma$ and
$Y_{\Iv'}^{\,\prime}=\Phi_{\Iv',h}\widetilde c_\sigma$ (section~\ref{sec:fourier-basis}).
The scalar factors cancel upon normalization, giving
\[
 \mathcal J_{\Iv}(\mathbf r)=\mathcal J_{\Iv'}^{\,\prime}(\mathbf r)
 =\widetilde c_\sigma\widetilde c_\sigma^\dagger
 \qquad \bigl(\Phi_{\Iv,h}(\mathbf r)\ne0,\quad
             \Phi_{\Iv',h}(\mathbf r)\ne0\bigr).
\]
This common helicity Jones ray fixes the relative phase of the two
axial components. The direction-dependent factor in
Eq.~\eqref{eq:helicityintegral} can still shift the relative phase
between the laboratory electric amplitudes of waves traveling in
different directions.

For two mutually
coherent modes with nonzero polarization overlap, the first amplitude
enters the interference coefficient conjugated. A difference between
the acquired phases shifts the fringes whenever it is nonzero modulo $2\pi$.
In a related construction, Hawton and Baylis showed that different choices
of the transverse-frame rotation $\chi(\theta,\phi)$ in momentum space can
yield localized photon basis states with different eigenvalues of
$J_z$~\cite{HawtonBaylis2005}.

If the multiplier is constant over the nonzero spectrum, both fields
differ only by an overall phase and internal interference is unchanged.
Conversely, if $\Ev'=e^{i\alpha}\Ev$ at every position, Fourier
uniqueness requires $e^{-i\sigma\chi}=e^{i\alpha}$ on that spectrum
(almost everywhere for a continuous density). A varying multiplier
therefore changes relative spectral phases. The next section calculates
how two overlapping waves reveal such a change.

\section{Relative phase and fringe shifts from changing the Stratton vector for two same-helicity waves}
\label{sec:helicity}

\subsection{Spatial intensity and phase scan}

Consider two mutually coherent monochromatic plane waves in vacuum
with the same angular frequency $\omega$ and the same helicity
$\sigma$. Their propagation directions $\nvec_1$ and $\nvec_2$ are
distinct. The two preparations have the same full complex Jones
function in their respective transverse frames, defined by $\Iv$ in the
first preparation and by $\Iv'$ in the second. In the preparation specified by $\Iv$, let
$\Fv_j=h_j\pol_{\sigma,\Iv}(\nvec_j)$ be the constant complex electric
amplitude of wave $j$. The polarization vector is normalized by
Eq.~\eqref{eq:helicity}, and $h_j$ includes the amplitude and phase of
the wave at the laboratory origin. We assume a stable relative phase
between $h_1$ and $h_2$ throughout the measurement.
Apply an additional phase $+\delta$ to wave 2. The total phasor and
the real electric field are
\begin{align*}
 \Ev(\mathbf r,\delta)
 &=\Fv_1 e^{ik\nvec_1\cdot\mathbf r}
   +\Fv_2 e^{ik\nvec_2\cdot\mathbf r+i\delta},\\
 \Ev_{\rm real}(\mathbf r,t;\delta)
 &=\tfrac12\left[
   \Ev(\mathbf r,\delta)e^{-i\omega t}
   +\Ev^*(\mathbf r,\delta)e^{i\omega t}\right].
\end{align*}

Assume an ideal point detector whose response is proportional to the
cycle average of $|\Ev_{\rm real}|^2$, with the same sensitivity to all
three electric components. On squaring the real field, the terms
proportional to $e^{\pm2i\omega t}$ average to zero over one period
$T=2\pi/\omega$. The two time-independent terms in the product are
each $\Ev^\dagger\Ev/4$. We divide out the detector response coefficient
and a factor of $1/2$, so that the resulting signal is
\begin{equation}
 D(\mathbf r,\delta)
 =\frac{2}{T}\int_0^T |\Ev_{\rm real}(\mathbf r,t;\delta)|^2\,\dd t
 =\Ev^\dagger(\mathbf r,\delta)\Ev(\mathbf r,\delta).
 \label{eq:pointresponse}
\end{equation}
We use this normalized detector signal as the intensity throughout
this section. The single-beam signals are $|h_1|^2$ and $|h_2|^2$.
In Eq.~\eqref{eq:pointresponse}, conjugating the amplitude of wave~1
in its inner product with the amplitude of wave~2 gives the coefficient
of the positive exponential below.
\begin{align}
 D(\mathbf r,\delta)
 &=D_0+C e^{i(\mathbf K\cdot\mathbf r+\delta)}
        +C^*e^{-i(\mathbf K\cdot\mathbf r+\delta)}
 \nonumber\\
 &=D_0+2|C|\cos[\mathbf K\cdot\mathbf r+\delta+\arg C],
 \label{eq:scan}\\
 D_0&=|h_1|^2+|h_2|^2,\qquad
 \mathbf K=k(\nvec_2-\nvec_1),\qquad
 C=\Fv_1^\dagger\Fv_2
   =h_1^*h_2\,\pol_{\sigma,\Iv}(\nvec_1)^\dagger
                 \pol_{\sigma,\Iv}(\nvec_2).
 \label{eq:coefficient}
\end{align}
In Eq.~\eqref{eq:coefficient}, the Hermitian inner product of the two
unit polarization vectors is their polarization overlap. Multiplying this
overlap by $h_1^*h_2$ gives the full interference coefficient $C$.
For $C\ne0$, the phase $\arg C$ in the cosine of Eq.~\eqref{eq:scan}
is the sum of the polarization overlap phase and the relative input
phase $\arg(h_1^*h_2)$, modulo $2\pi$. When $C=0$, the signal reduces
to $D_0$.

For $C\ne0$ and fixed $\delta$, the maxima lie on planes
$\mathbf K\cdot\mathbf r=2\pi\ell-\delta-\arg C$ with integer
$\ell$. If $\gamma$ is the angle between the two propagation directions,
$|\nvec_2-\nvec_1|=2\sin(\gamma/2)$, so adjacent maxima are separated
along $+\mathbf K$ by
\begin{equation}
 \Lambda=\frac{2\pi}{|\mathbf K|}
        =\frac{\lambda}{2\sin(\gamma/2)},\qquad
 \lambda=\frac{2\pi}{k}.
 \label{eq:fringespacing}
\end{equation}
With the detector held at $\mathbf r_0$, one reads the same phase by
scanning $\delta$. The maximum is at
\begin{equation}
 \delta_{\max}=-\mathbf K\cdot\mathbf r_0-\arg C
               \pmod{2\pi}.
 \label{eq:scanmaximum}
\end{equation}
Measure position along the fringe normal $+\mathbf K$, and let
$s_0=\mathbf K\cdot\mathbf r_0/|\mathbf K|$ be the detector coordinate.
At a reference setting $\delta_0$ of the phase added to wave 2, the
bright plane of order $\ell$ has coordinate $s_\ell$ satisfying
$|\mathbf K|s_\ell+\delta_0+\arg C=2\pi\ell$. Subtracting the
fixed-point peak condition in Eq.~\eqref{eq:scanmaximum} eliminates
$\arg C$. With the fringe spacing $\Lambda$ of Eq.~\eqref{eq:fringespacing},
the signed offset of the reference bright plane from the detector is
\[
 \frac{s_\ell-s_0}{\Lambda}
 \equiv \frac{\delta_{\max}-\delta_0}{2\pi}\pmod{1}.
\]
For example, if adding $+\pi/2$ to $\delta_0$ brings the detector to
maximum intensity, the reference pattern has a bright plane $\Lambda/4$
from the detector along $+\mathbf K$. During the scan, increasing
$\delta$ by $\Delta\delta$ moves that plane by
$-\Delta\delta/|\mathbf K|$, since its total phase stays at $2\pi\ell$.

The maximum and minimum signals are $D_0\pm2|C|$. Their difference
divided by their sum gives the visibility $2|C|/D_0$.

\subsection{Changing the Stratton vector}

Let $\chi_j=\chi(\nvec_j)$ denote the angle from the transverse frame
generated by $\Iv$ to that generated by $\Iv'$, with the right-hand
sign convention of Eq.~\eqref{eq:framechange}. In a passive
change of frame at fixed laboratory field [Eq.~\eqref{eq:passive}],
the new basis vector is
$\pol_{\sigma,\Iv'}(\nvec_j)=e^{-i\sigma\chi_j}
\pol_{\sigma,\Iv}(\nvec_j)$ and the scalar amplitude of wave $j$ in this basis is
$e^{+i\sigma\chi_j}h_j$. These factors cancel in each $\Fv_j$.
In Eq.~\eqref{eq:coefficient}, the product $h_1^*h_2$ gains the factor
$e^{+i\sigma(\chi_2-\chi_1)}$, and the polarization overlap gains
its inverse. The interference coefficient $C$ is therefore unchanged.

Consider now the two preparations specified by Eq.~\eqref{eq:active}.
For each of the two fixed wave vectors the source produces the same
Jones column $h_j\widetilde c_\sigma$ in the respective frames, keeping
both the modulus and the phase of $h_j$ fixed. For the two directions
$\nvec_1$ and $\nvec_2$ the Fourier integral in
Eq.~\eqref{eq:helicityintegral} reduces to a sum in which the electric
amplitude of wave $j$ is
$\Fv'_j=h_j e^{-i\sigma\chi_j}\pol_{\sigma,\Iv}(\nvec_j)
=e^{-i\sigma\chi_j}\Fv_j$. On adding the same phase $+\delta$ to
wave~2 as in the first preparation, we thus obtain
\begin{equation}
 \Ev'(\mathbf r,\delta)
 =e^{-i\sigma\chi_1}\Fv_1 e^{ik\nvec_1\cdot\mathbf r}
  +e^{-i\sigma\chi_2}\Fv_2 e^{ik\nvec_2\cdot\mathbf r+i\delta}.
 \label{eq:helicityfield}
\end{equation}
Let us first consider either wave in Eq.~\eqref{eq:helicityfield}
separately. In its electric coherency matrix the amplitude and its
Hermitian conjugate refer to the same direction $\nvec_j$.
The factors $e^{-i\sigma\chi_j}$ and $e^{+i\sigma\chi_j}$
therefore cancel, giving
$\Fv'_j(\Fv'_j)^\dagger=\Fv_j\Fv_j^\dagger$. Every fixed analyzer
thus records the same single-beam intensity in the two preparations,
and the Stokes parameters are unchanged.
Section~\ref{sec:active} showed that the normalized coherency matrices
obtained by projecting the fields along the respective Stratton vectors
identify the same helicity Jones ray. We now see that even with the
analyzer fixed in the laboratory, conventional polarimetry on either
wave alone cannot distinguish the two preparations without an
independent optical phase reference.

When the two waves interfere, the coefficient
$C=\Fv_1^\dagger\Fv_2$ in Eq.~\eqref{eq:coefficient} involves the
electric amplitudes of waves traveling in different directions.
In the second preparation, conjugation of the amplitude of wave~1
changes its phase factor to $e^{+i\sigma\chi_1}$, while the phase
factor of wave~2 remains $e^{-i\sigma\chi_2}$. For nonzero polarization
overlap the interference term thus retains the difference between
the phases acquired by the two waves. Substituting the amplitudes
of Eq.~\eqref{eq:helicityfield} into Eq.~\eqref{eq:coefficient} gives
\begin{equation}
 C'=(e^{-i\sigma\chi_1}\Fv_1)^\dagger
       (e^{-i\sigma\chi_2}\Fv_2)
    =e^{-i\sigma\Delta\chi}C,\qquad
 \Delta\chi=\chi_2-\chi_1.
 \label{eq:phase}
\end{equation}
For $C\ne0$, take $\Delta\arg C$, $\Delta\delta_{\max}$, and $\Delta s$
as the values in the second preparation minus those in the first,
comparing scan peaks at the same detector point $\mathbf r_0$ and
positions $s_\ell$ of the same fringe order at the same applied phase $\delta_0$.
\begin{equation}
 \frac{2\pi}{\Lambda}\,\Delta s
 \equiv \Delta\delta_{\max}
 \equiv -\Delta\arg C
 \equiv \sigma\Delta\chi \pmod{2\pi}.
 \label{eq:fringeshift}
\end{equation}
The scan phase must compensate the change in $\arg C$ to recover the
intensity maximum, and the conversion following Eq.~\eqref{eq:scanmaximum}
gives the bright-fringe displacement with the same sign as the scan-peak
shift when displacement is taken as positive along $+\mathbf K$.
The two endpoint patterns determine $\Delta s$ only modulo $\Lambda$.
Measuring the accumulated displacement requires following the same
bright fringe continuously as the preparation changes, with the
applied phase held fixed.

\subsection{A quarter-period example}
\label{sec:quarter-period}

\begin{figure}[htbp]
\centering
\begin{tikzpicture}[font=\small,x=1.10cm,y=2.12cm]
 \draw[->] (0,0.25)--(8.35,0.25);
 \draw[->] (0,0.25)--(0,1.66);
 \node[rotate=90] at (-.93,1.0) {$D/D_0$};
 \foreach \x/\p/\s in {0/{-\pi/2}/{-1/4},2/0/0,4/{\pi/2}/{1/4},6/{\pi}/{1/2},8/{3\pi/2}/{3/4}}{
  \draw (\x,0.25)--(\x,0.21) node[below] {$\p$};
  \draw (\x,1.68)--(\x,1.72) node[above] {$\s$};}
 \draw (0,1.68)--(8,1.68);
 \node at (4,2.06) {Position along the fringe normal, $s_\parallel/\Lambda$ \ ($\delta=0$)};
 \node at (4,-0.13) {Phase added to beam 2, $\delta$ \ ($\mathbf r=0$)};
 \foreach \y/\lab in {0.5/{1/2},1/{1},1.5/{3/2}}{
  \draw[gray!45,dotted] (0,\y)--(8,\y);
  \draw (0,\y)--(-.08,\y) node[left] {$\lab$};}
 \draw[firstscan,thick,samples=101,domain=0:8] plot (\x,{1+.5*cos(45*\x-90+45)});
 \draw[secondscan,thick,dashed,samples=101,domain=0:8] plot (\x,{1+.5*cos(45*\x-90-45)});
 \draw[firstscan,thick] (1.90,-.38)--(2.65,-.38) node[right,black] {$\Iv$};
 \draw[secondscan,thick,dashed] (4.65,-.38)--(5.40,-.38) node[right,black] {$\Iv'$};
\end{tikzpicture}
\caption{Two intensity distributions for equal-amplitude waves of helicity
$\sigma=+1$ and relative input phase $\phi_h=0$, calculated from
Eq.~\eqref{eq:exampledistribution}. For a spatial measurement at
$\delta=0$, read the upper axis, where
$s_\parallel=\mathbf K\cdot\mathbf r/|\mathbf K|$. The maximum moves
from $-\Lambda/8$ to $+\Lambda/8$. For a scan at the laboratory origin,
read the lower axis. The same two maxima occur at $-\pi/4$ and $+\pi/4$.}
\label{fig:phasefringes}
\end{figure}
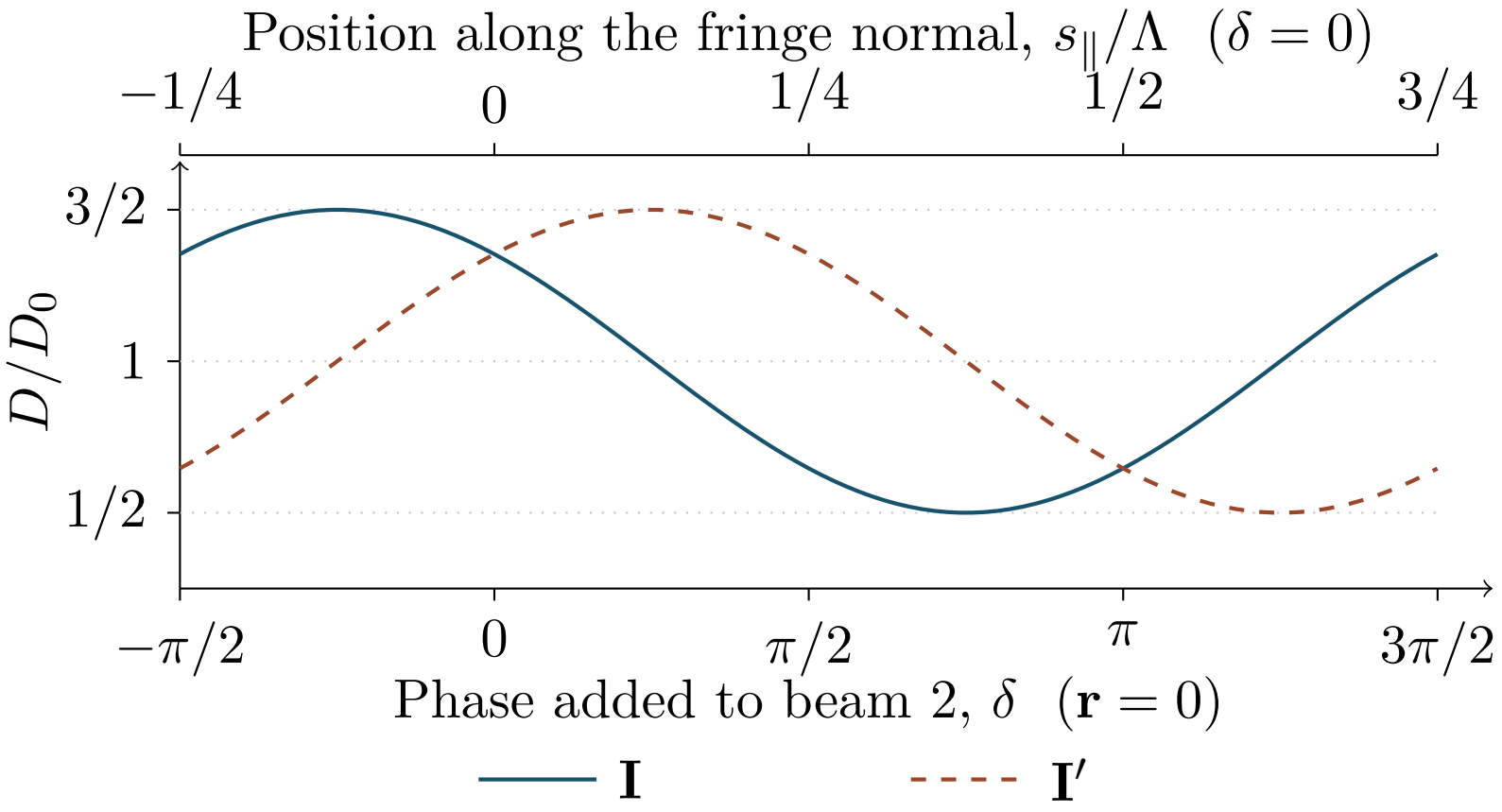

Choose the two preparation vectors and the two propagation directions as
\begin{equation}
 \Iv=(\ex+\ez)/\sqrt2,\qquad \Iv'=(\ex-\ez)/\sqrt2,\qquad
 \nvec_1=\ez,\qquad \nvec_2=\ey .
 \label{eq:phasegeometry}
\end{equation}
For wave 1, the two projections of the preparation vectors onto its
transverse plane agree. In both settings
$\uv(\nvec_1)=-\ex$ and $\vv(\nvec_1)=-\ey$, and hence $\chi_1=0$.
For wave 2, the first frame has
\begin{equation*}
 \uv_{\Iv}(\nvec_2)=-\frac{\ex+\ez}{\sqrt2},\qquad
 \vv_{\Iv}(\nvec_2)=\frac{-\ex+\ez}{\sqrt2}.
\end{equation*}
In the second frame, $\uv_{\Iv'}(\nvec_2)=\vv_{\Iv}(\nvec_2)$ and
$\vv_{\Iv'}(\nvec_2)=-\uv_{\Iv}(\nvec_2)$. Thus the old and new
$\uv$ axes are perpendicular, and their ordered cross product is
$\uv_{\Iv}(\nvec_2)\times\uv_{\Iv'}(\nvec_2)
=\uv_{\Iv}(\nvec_2)\times\vv_{\Iv}(\nvec_2)=+\ey$.
By the right-hand rule about $+\ey$, the rotation from the first
frame to the second is therefore $\chi_2=+\pi/2$, in agreement with
Eq.~\eqref{eq:transition}. To obtain the initial polarization overlap, use
Eq.~\eqref{eq:helicity} to write
\begin{align*}
 \pol_{\sigma,\Iv}(\nvec_1)&=-\frac{\ex+i\sigma\ey}{\sqrt2},
 &
 \pol_{\sigma,\Iv}(\nvec_2)
   &=\frac{-(1+i\sigma)\ex+(-1+i\sigma)\ez}{2},\\
 \pol_{\sigma,\Iv}(\nvec_1)^\dagger\pol_{\sigma,\Iv}(\nvec_2)
   &=\frac{1+i\sigma}{2\sqrt2}=\frac12e^{i\sigma\pi/4}.
\end{align*}
Multiplying this overlap by $h_1^*h_2$ and applying Eq.~\eqref{eq:phase}
gives the interference coefficients for the two preparations,
\begin{equation}
 C=\tfrac12 h_1^*h_2 e^{i\sigma\pi/4},\qquad
 C'=\tfrac12 h_1^*h_2 e^{-i\sigma\pi/4}.
 \label{eq:phasenum}
\end{equation}
Write $\phi_h=\arg(h_1^*h_2)$. Since $\mathbf K=k(\ey-\ez)$,
for equal nonzero $|h_1|$ and $|h_2|$ the two spatial signals are
\begin{align}
 \frac{D(\mathbf r,\delta)}{D_0}
  &=1+\tfrac12\cos[\delta+k(y-z)+\phi_h+\sigma\pi/4],\nonumber\\
 \frac{D'(\mathbf r,\delta)}{D_0}
  &=1+\tfrac12\cos[\delta+k(y-z)+\phi_h-\sigma\pi/4].
 \label{eq:exampledistribution}
\end{align}
Here $y$ and $z$ are laboratory coordinates. In each run the normalized
extrema are $3/2$ and $1/2$. The total signal thus has visibility $1/2$ and
spatial period $\Lambda=\lambda/\sqrt2$. We compare the scan peaks
at the same detector point $\mathbf r_0$. At the same applied phase
$\delta_0$, we match a bright fringe in the first pattern to the
nearest bright fringe in the second. In both comparisons we subtract
the value in the first preparation from that in the second. Since
$\Delta\chi=\chi_2-\chi_1=+\pi/2$, Eq.~\eqref{eq:fringeshift} gives
a scan-peak shift of $+\pi/2$ and a bright-fringe displacement of
$\Lambda/4$ along $+\mathbf K$ for $\sigma=+1$.
For $\sigma=-1$, the scan peak shifts by $-\pi/2$ and the bright fringe
moves by $\Lambda/4$ along $-\mathbf K$. Figure~\ref{fig:phasefringes}
shows the corresponding point-detector scans for $\sigma=+1$ and
$\mathbf r_0=0$, with $\phi_h=0$. Their maxima occur at
$-\pi/4$ and $+\pi/4$ modulo $2\pi$.

For each wave in Eq.~\eqref{eq:phasegeometry}, the two Stratton
vectors have transverse projections of equal length,
\[
 d_{\Iv}(\nvec_1)=d_{\Iv'}(\nvec_1)=\frac{1}{\sqrt2},\qquad
 d_{\Iv}(\nvec_2)=d_{\Iv'}(\nvec_2)=1 .
\]
With the same $h_1$, $h_2$, and $\delta$ in both runs, we apply the
projection formula of section~\ref{sec:fourier-basis} along $\Iv$ in the first run and
along $\Iv'$ in the second to obtain
\[
 Y_{\Iv}(\mathbf r,\delta)=Y_{\Iv'}^{\,\prime}(\mathbf r,\delta)
 =\left(\frac{h_1}{\sqrt2}e^{ikz}+h_2e^{iky+i\delta}\right)
 \widetilde c_\sigma .
\]
The complex axial electric and magnetic amplitudes thus agree everywhere
even before normalization. Equality of these projections along different
directions does not imply equality of the interference coefficients
formed from the full laboratory electric amplitudes. By
Eq.~\eqref{eq:phasenum}, the phase of the interference coefficient
changes by $-\sigma\pi/2$, shifting the fringes by $\Lambda/4$.

\subsection{Establishing the phase reference}
\label{sec:phase-reference}

The comparison uses a common origin of the applied phase $\delta$.
The equality of the axial field amplitudes in section~\ref{sec:quarter-period} already
assumes the same complex weights $h_1$ and $h_2$ and the same value
of $\delta$ in both preparations. At a fixed phase-shifter reading,
the optical path difference and the scalar phases of the wave plates
can change the relative phase between the arms from one run to the
next, so we must establish the common zero independently.
One way to realize the physical rotations in Eq.~\eqref{eq:helicityfield}
is to place two ideal half-wave plates in each beam. In the original
transverse frame, a plate with fast-axis angle $\alpha$ is represented,
up to its scalar phase, by $H(\alpha)=R(\alpha)J R(-\alpha)$, where
$J=\operatorname{diag}(1,-1)$. Since
$J R(\zeta)J=R(-\zeta)$, two plates with angles $\alpha_j,\beta_j$
in that order give
\begin{equation}
 H(\beta_j)H(\alpha_j)
 =R(\beta_j)J R(\alpha_j-\beta_j)J R(-\alpha_j)
 =R[2(\beta_j-\alpha_j)] .
 \label{eq:waveplatepair}
\end{equation}
The reference setting uses $\beta_j=\alpha_j$. For the second scan,
set $2(\beta_j-\alpha_j)=\chi_j$ for each wave. In the geometry of
Eq.~\eqref{eq:phasegeometry}, this keeps the first pair at its reference
setting and changes the relative plate angle in the second pair by
$\pi/4$.

At each plate setting, send linearly polarized reference light of the
signal wavelength through the same two arms, wave plates, and
polarization-independent phase shifter. In the geometry of
Eq.~\eqref{eq:phasegeometry}, choose the
incident unit polarization vectors $\mathbf q_1=\ex$ and
$\mathbf q_2=(\ex+\ez)/\sqrt2$. In the first preparation both plate
pairs leave these vectors unchanged. In the second preparation the
first pair still gives $\mathbf q'_1=\ex$, while the second rotates
$\mathbf q_2$ through $+\pi/2$ about $+\ey$, giving
$\mathbf q'_2=(\ex-\ez)/\sqrt2$. The first reference beam selects the
$\ex$ component of the second in their polarization overlap, so
\[
 \mathbf q_1\cdot\mathbf q_2=\frac{1}{\sqrt2},\qquad
 \mathbf q'_1\cdot\mathbf q'_2=\frac{1}{\sqrt2}.
\]
Both overlaps are positive real numbers. The polarization rotation
therefore contributes zero change to the phase of the reference fringe.

Let $p=A,B$ denote the first and second preparations, respectively.
For either the signal or the reference, let $\Fv_{j,p}$ be the
laboratory electric amplitude obtained by applying the rotation in
Eq.~\eqref{eq:waveplatepair} to wave $j$ with its prescribed input
phase. By Eq.~\eqref{eq:coefficient}, the full interference coefficient
$C_p=\Fv_{1,p}^\dagger\Fv_{2,p}$ includes the relative input phase
and the phase of the polarization overlap. For the signal, the first
equality in Eq.~\eqref{eq:helicitybasis} shows that $\Fv_{j,B}$
already contains the factor $e^{-i\sigma\chi_j}$ due to the rotation.

In deriving Eq.~\eqref{eq:waveplatepair} we factored out the scalar
phase of each plate. Let $\gamma_{j,p}$ be the phase added to the
prescribed input phase at the laboratory origin by the optical path
of arm $j$ and the two scalar phases omitted in that equation.
With the scan phase $\delta$ kept separate, the actual electric
amplitude in arm $j$ and the additional phase of arm~2 relative to
arm~1 are, respectively,
\[
 \Fv_{j,p}^{\rm act}=e^{i\gamma_{j,p}}\Fv_{j,p},\qquad
 \eta_p=\gamma_{2,p}-\gamma_{1,p}.
\]
The coefficient of $e^{i(\mathbf K\cdot\mathbf r+\delta)}$ in the
actual interference signal is consequently
\[
 C_p^{\rm act}=(\Fv_{1,p}^{\rm act})^\dagger\Fv_{2,p}^{\rm act}
 =e^{i(\gamma_{2,p}-\gamma_{1,p})}\Fv_{1,p}^\dagger\Fv_{2,p}
 =e^{i\eta_p}C_p .
\]
The additional phase leaves $|C_p|$ unchanged. For $C_p\ne0$,
substitution of $C_p^{\rm act}$ into Eq.~\eqref{eq:scan} gives
the signal at the fixed detector point $\mathbf r_0$,
\[
 D_p(\mathbf r_0,\delta)=D_0+2|C_p|
 \cos(\mathbf K\cdot\mathbf r_0+\delta+\arg C_p+\eta_p).
\]
If the optical path and plate phases are included in the amplitudes
used to evaluate Eq.~\eqref{eq:coefficient}, the resulting phase is
already $\arg C_p^{\rm act}\equiv\arg C_p+\eta_p\pmod{2\pi}$.
Adding $\eta_p$ again would count it twice. Applying the maximum
condition of Eq.~\eqref{eq:scanmaximum} to this signal gives the
peak position on the phase-shifter scale,
\[
 \delta_{\max,p}\equiv-\mathbf K\cdot\mathbf r_0-\arg C_p-\eta_p
 \pmod{2\pi}.
\]
To establish a common zero, measure each signal peak relative to its
reference peak, using $\delta-\delta_{\max,p}^{\rm ref}$ as the scan
coordinate in preparation $p$. Keep the signal input relative phase
$\phi_h$ and the reference input relative phase reproducible between
$A$ and $B$, or independently measure and correct their changes.
Interleave the signal and reference scans at each plate
setting closely enough that both sample the same differential scalar phase.

Take each peak shift as the value in $B$ minus that in $A$, and write
$\Delta\eta=\eta_B-\eta_A$. At fixed relative input phase for the signal,
Eq.~\eqref{eq:phase} gives $\Delta\arg C^{\rm sig}=-\sigma\Delta\chi$.
The reference polarization overlap has zero phase at both settings, so
$\Delta\arg C^{\rm ref}$ equals the change in the relative input phase
of the reference beams. It vanishes when that phase is reproducible.
If the input phase drifts, subtracting the independently measured drift
from $\Delta\arg C^{\rm ref}$ leaves zero. With the relative input phases
reproduced or their changes corrected, the peak shifts on
the phase-shifter scale are
\[
 \Delta\delta_{\max}^{\rm sig}\equiv \sigma\Delta\chi-\Delta\eta,\qquad
 \Delta\delta_{\max}^{\rm ref}\equiv -\Delta\eta \pmod{2\pi}.
\]
Thus the change of the signal peak relative to the common zero is
$\Delta\delta_{\max}^{\rm sig}-\Delta\delta_{\max}^{\rm ref}
\equiv\sigma\Delta\chi\pmod{2\pi}$ because the reference subtraction cancels
the change in the differential phase from the optical paths and plates.

Cancellation of $\Delta\eta$ suffices to test the scan-peak shift
$\sigma\Delta\chi$ predicted by Eq.~\eqref{eq:fringeshift}.
Let $Y_A^{\rm act}$ and $Y_B^{\rm act}$ denote the columns of actual
axial electric and magnetic amplitudes of the signal along $\Iv$ and
$\Iv'$, respectively. In each arm the two amplitudes acquire the same
scalar phase. At a phase-shifter reading $\delta_p$, factoring
$e^{i\gamma_{1,p}}$ out of $Y_p^{\rm act}$ leaves $\delta_p+\eta_p$
as the effective scan phase. For the geometry and fixed complex
weights of section~\ref{sec:quarter-period}, comparison at equal effective scan phases gives
\[
 Y_B^{\rm act}(\mathbf r,\delta_B)
 =e^{i(\gamma_{1,B}-\gamma_{1,A})}Y_A^{\rm act}(\mathbf r,\delta_A),
 \qquad \delta_B+\eta_B\equiv\delta_A+\eta_A\pmod{2\pi}.
\]
The common factor $e^{i\gamma_{1,p}}$ cancels in $C_p^{\rm act}$,
so the peak shifts cannot determine the overall phase difference
$\gamma_{1,B}-\gamma_{1,A}$ between preparations. To verify the
equality of the complex axial electric and magnetic amplitudes in
section~\ref{sec:quarter-period}, one would also need a common optical phase reference
that remains coherent across the two preparations.

The Stokes parameters measured on each beam separately are insensitive
to these scalar phases. The spatial pattern
also requires a readout that can resolve the variation along $\mathbf K$.
Spatial averaging across many fringes can suppress the cross term.

For two coherent fields with $C\ne0$,
Pancharatnam's criterion defines the phase advance of the second field
over the first as the phase retardation that must be applied to the
second to maximize the detected intensity~\cite{Pancharatnam}.
The phase of the full interference coefficient $C$ in
Eq.~\eqref{eq:coefficient} includes the relative input phase
$\phi_h=\arg(h_1^*h_2)$.
Equation~\eqref{eq:phase} obtains the change in $\arg C$ by comparing
only the endpoint fields $\Fv_1,\Fv_2$ of the first preparation and
$\Fv'_1,\Fv'_2$ of the second. These endpoint fields are complex
electric-field amplitudes in the laboratory frame, including their input
phases, and reexpressing them in other local transverse frames preserves
the full interference coefficient of each preparation and hence the
predicted fringe displacement. Fixing the propagation direction of
each beam rules out transport on the sphere of directions. The wave
plates can still change the polarization in either arm.
For a closed polarization path on the
Poincar\'e sphere, the geometric phase is minus half the oriented
solid angle enclosed by the path~\cite{Berry}. To interpret the
change in $\arg C$ as a difference of geometric phases between the
two arms, one must specify the polarization path through each plate
pair at both settings and show how the differential dynamical phase
is eliminated. The reference subtraction above cancels the change
in any differential scalar phase shared by the signal and reference
at each setting.

\section{Inferring a candidate Stratton axis from polarization lines and independently testing its visibility prediction}
\label{sec:axis}

Beams 1 and 2 supply the polarization lines for inferring a candidate
axis. With this axis fixed, the visibility of beams 3 and 4 tests their
predicted overlap magnitude. Separate polarimetry on those beams checks
whether all four share the specified Jones ray in the local frames.

\subsection{Recovering the axis from polarization lines}

Consider a finite set of plane waves at the same vacuum wavenumber
$k$. Their propagation directions $\nvec_j$ are distinct and known, and
their electric Fourier amplitudes $\Fv_j$ are nonzero. Suppose a source
uses a single real unit vector $\Is$ and prepares the second linear
basis state of Eq.~\eqref{eq:frame} in each direction. The resulting
Jones columns and laboratory amplitudes are
\begin{equation}
 \jj_{\Is,j}=f_j(0,1)^{\mathsf T},\qquad
 \Fv_j=f_j\vv_{\Is}(\nvec_j)
     =f_j\frac{\Is\times\nvec_j}{d_{\Is}(\nvec_j)} .
 \label{eq:family}
\end{equation}
The complex weights $f_j$ include the amplitudes and phases, and may
vary from beam to beam. All populated directions must satisfy
$d_{\Is}(\nvec_j)>0$. In the notation of section~\ref{sec:fourier-basis}, the Jones columns
in Eq.~\eqref{eq:family} share the ray spanned by
$\xi=(0,1)^{\mathsf T}$. The first component of
Eq.~\eqref{eq:axialmode} gives
$-\Is\cdot\Fv_j=d_{\Is}(\nvec_j)f_j\xi_1=0$ for every beam. Hence
the electric field of each beam has zero projection along the common
Stratton axis, and $\Is\cdot\Ev(\mathbf r)=0$ everywhere.

Conversely, let $\Iv$ be a real unit vector for which all populated
directions are regular. If $\Iv\cdot\Fv_j=0$ for every beam,
Eq.~\eqref{eq:axialmode} gives
$-\Iv\cdot\Fv_j=d_{\Iv}(\nvec_j)a_{u,j}=0$. Since
$d_{\Iv}(\nvec_j)>0$, the first Jones component $a_{u,j}$ vanishes.
Since $\Fv_j\ne0$, the second component $a_{v,j}$ is nonzero.
With $f_j=a_{v,j}$ we thus have $\jj_{\Iv,j}=f_j(0,1)^{\mathsf T}$.
Reconstructing $\Fv_j$ by Eq.~\eqref{eq:frame}, we recover
Eq.~\eqref{eq:family} with $\Is=\Iv$. Thus for regular directions
and unspecified complex weights, zero axial electric amplitude in
each beam is necessary and sufficient for the polarization structure
of Eq.~\eqref{eq:family}.

Observing $\Iv\cdot\Ev(\mathbf r_0)=0$ at a single point does not
establish that $\Iv\cdot\Fv_j=0$ for every beam. Nonzero projections
of different plane waves can cancel there by destructive interference.
In our four-beam test we therefore measure the polarization lines of
beams 1 and 2 separately, so that each beam supplies its own
orthogonality condition on the candidate axis.

For each isolated beam, let an ideal linear analyzer transmit along
a unit vector $\boldsymbol\ell$ making angle $\psi$ with the
polarization line. Its signal is proportional to
$|\boldsymbol\ell\cdot\Fv_j|^2=|f_j|^2\cos^2\psi$. At maximum
transmission the analyzer axis coincides with the polarization line,
so the analyzer setting gives the line's orientation modulo $\pi$. Extinction
in the orthogonal setting checks the assumed linear polarization.
In common laboratory axes, choose either real unit representative
$\mathbf e_j$ of each measured line. By transversality,
$\mathbf e_j\cdot\nvec_j=0$. Writing $\Fv_j=a_j\mathbf e_j$ with
a nonzero complex amplitude $a_j$, we see that $\Iv\cdot\Fv_j=a_j(\mathbf e_j\cdot\Iv)$
vanishes precisely when $\mathbf e_j\cdot\Iv=0$. Form the matrix
$M$ with rows $\mathbf e_j^{\mathsf T}$. A real unit vector $\Iv$
is therefore compatible with the measured lines under
Eq.~\eqref{eq:family} if and only if
\begin{equation}
 M\Iv=0,\qquad d_{\Iv}(\nvec_j)>0\quad\text{for every populated }j .
 \label{eq:criterion}
\end{equation}
By transversality and Eq.~\eqref{eq:criterion}, $\mathbf e_j$ is normal
to the plane spanned by $\Iv$ and $\nvec_j$. Hence
$\mathbf e_j=s_j\vv_{\Iv}(\nvec_j)$ with $s_j=\pm1$.
Reversing $\mathbf e_j$ changes the signs of both $s_j$ and $a_j$,
leaving $f_j=s_j a_j$ unchanged.

Suppose first that $M$ has a row for every beam. At rank two all
the polarization lines span a plane whose normal line is the null
space of $M$. One must still
check that this line is nonparallel to every populated direction $\nvec_j$.
If it is parallel to even one of them, both unit vectors on the line
give $d_{\Iv}(\nvec_j)=0$ for that beam, and there is no other candidate.
If the check holds for every beam, the line is the unique unoriented
Stratton axis. Its two unit representatives, $\Iv$ and $-\Iv$, describe
the same axis $[\Iv]=\{\Iv,-\Iv\}$. In this inference the complex
weights $f_j$ are not independently specified. Since
$\vv_{-\Iv}(\nvec_j)=-\vv_{\Iv}(\nvec_j)$, reversing $\Iv$ together
with all the weights gives, for each beam,
\[
 (-f_j)\vv_{-\Iv}(\nvec_j)=f_j\vv_{\Iv}(\nvec_j)=\Fv_j .
\]
Thus both choices give the same laboratory Fourier amplitudes and the
same superposed electric field.

At rank one the unit null vectors form a circle. Excluding the finitely
many poles still leaves infinitely many unoriented axes. At rank three
the null space contains only the zero vector.

In the four-beam test we form $M$ from the polarization lines of
beams 1 and 2 alone. If these lines are nonparallel, the two rows
are independent, so $M$ necessarily has rank two. The common normal
to these lines gives the unoriented axis
\begin{equation}
 [\widehat{\Is}]=
 \left[\frac{\mathbf e_1\times\mathbf e_2}
 {|\mathbf e_1\times\mathbf e_2|}\right].
 \label{eq:axis}
\end{equation}
Choosing the opposite representative of either line changes only the
sign of the cross product. The estimate uses polarization lines alone,
which can be measured without the relative scalar phases of the beams.
Any axis compatible with Eq.~\eqref{eq:family} for all four beams
must be normal to both lines. If regular in all four directions, the
axis in Eq.~\eqref{eq:axis} is the unique candidate. The polarization
lines of beams 3 and 4 still need to be checked against this axis.

The sensitivity of this estimate follows from the two-row Gram matrix.
Let $h_{12}=\mathbf e_1\cdot\mathbf e_2$ for the chosen unit representatives
of the two ideal polarization lines. Reversing either representative alone
changes the sign of $h_{12}$, so the lines determine only $|h_{12}|$. Then
\begin{equation}
 MM^{\mathsf T}=
 \begin{pmatrix}1&h_{12}\\ h_{12}&1\end{pmatrix},
 \qquad s_2=\sqrt{1-|h_{12}|},
 \label{eq:axisgram}
\end{equation}
where $s_2$ is the smaller singular value of $M$, since the eigenvalues
of $MM^{\mathsf T}$ are $1\pm h_{12}$. Write the observed two-row matrix as $M+H$,
with measured and ideal line representatives aligned in sign, and
let $\widehat{\Is}$ be its unit null vector. For the angle
$\epsilon=\arccos|\widehat{\Is}\cdot\Is|$ between the estimated and ideal
axes, the part of $\widehat{\Is}$ perpendicular to $\Is$ has norm
$\sin\epsilon$. The ideal matrix annihilates the part along $\Is$ and
acts on its perpendicular plane with smallest singular value $s_2$.
Using $(M+H)\widehat{\Is}=0$ therefore gives
\begin{equation}
 s_2\sin\epsilon\leq\|M\widehat{\Is}\|
   =\|H\widehat{\Is}\|\leq\|H\|_2 ,
 \label{eq:axiserror}
\end{equation}
where $\|H\|_2$ is the spectral norm. Let $\theta=\arccos|h_{12}|$
be the smaller angle between the two ideal unoriented polarization
lines. For $0<\theta\leq\pi/2$, Eqs.~\eqref{eq:axisgram} and
\eqref{eq:axiserror} give
\[
 s_2=\sqrt{1-\cos\theta}=\sqrt{2}\sin(\theta/2),\qquad
 \sin\epsilon\leq\frac{\|H\|_2}{\sqrt{2}\sin(\theta/2)} .
\]
As the lines approach parallelism, the two orthogonality conditions
on the axis approach the same condition. Since $s_2\simeq\theta/\sqrt{2}$
for small $\theta$ in radians, a given error in the measured polarization
directions can then produce a larger angular error in the inferred axis.

The stability with which the axis can be inferred thus depends on
the angle between the two polarization lines. For a given $\|H\|_2$,
the bound on $\sin\epsilon$ in Eq.~\eqref{eq:axiserror} is smallest
when the lines are perpendicular. The regularity of the local
transverse frame for wave $j$ depends on the angle between the
inferred axis and the propagation direction $\nvec_j$. The sine of
this angle, $d_{\widehat{\Is}}(\nvec_j)=|\widehat{\Is}\times\nvec_j|$,
is the length of the transverse projection of $\widehat{\Is}$.
Even two perpendicular polarization lines can have a common normal
parallel to one of the propagation directions. We must therefore
check the regularity condition in Eq.~\eqref{eq:criterion} for each
wave separately.

Even in the presence of measurement error, any two nonparallel measured
lines have an exact common normal. The axis obtained by their cross
product in Eq.~\eqref{eq:axis} therefore satisfies both measured
orthogonality conditions by construction. To test the common-axis
hypothesis, we hold the axis determined from beams 1 and 2 fixed and
compare the fringe visibility predicted for beams 3 and 4 with the
visibility measured using those two beams alone.

\subsection{Predicting visibility from the calibrated axis}
\label{sec:visibility-prediction}

Equation~\eqref{eq:axis} gives the sole candidate $[\widehat{\Is}]$
for a common unoriented axis. Check its regularity in all four
directions. Keep the source settings fixed and block beams 1 and 2.
Let beams 3 and 4 overlap in their original directions and change
only the phase of beam 4 by $+\delta$. If both beams also obey the
preparation rule of Eq.~\eqref{eq:family} for this axis, the field
at the detector is
\begin{equation}
 \Ev_{34}(\mathbf r,\delta)=
 f_3\vv_{\widehat{\Is}}(\nvec_3)e^{ik\nvec_3\cdot\mathbf r}
 +f_4\vv_{\widehat{\Is}}(\nvec_4)e^{ik\nvec_4\cdot\mathbf r+i\delta}.
 \label{eq:testfield}
\end{equation}
By Eq.~\eqref{eq:family}, beams 3 and 4 share the Jones ray spanned
by $\xi=(0,1)^{\mathsf T}$. For either unit representative $\Iv$ of
the candidate axis, Eq.~\eqref{eq:frame} gives the laboratory unit
polarization vectors $m_{\Iv}(\nvec_3)\xi$ and $m_{\Iv}(\nvec_4)\xi$.
Their signed polarization overlap is therefore
\[
 q_{34}(\Iv)=\xi^\dagger m_{\Iv}^\dagger(\nvec_3)m_{\Iv}(\nvec_4)\xi .
\]
The identity $m_{\Iv}^\dagger(\nvec)m_{\Iv}(\nvec)=\mathbf{1}_2$
in Eq.~\eqref{eq:frame} applies at a single direction. At different
directions the local frames can map the same $\xi$ to nonparallel
laboratory vectors, in which case $|q_{34}|<1$.
The predicted dot product of the two real unit polarization vectors is
\begin{equation}
 q_{34}(\Iv)=\vv_{\Iv}(\nvec_3)\cdot\vv_{\Iv}(\nvec_4)
  =\frac{\nvec_3\cdot\nvec_4-(\Iv\cdot\nvec_3)(\Iv\cdot\nvec_4)}
  {d_{\Iv}(\nvec_3)d_{\Iv}(\nvec_4)} .
 \label{eq:overlap}
\end{equation}
The numerator follows by contracting
$(\Iv\times\nvec_3)\cdot(\Iv\times\nvec_4)$ and using $|\Iv|=1$.
Choosing the opposite unit representative of the axis reverses both
unit polarization vectors and preserves their dot product.

Assume initially that the two test beams are mutually coherent, with
constant $f_3,f_4$ throughout the scan. For the isotropic electric
point response of Eq.~\eqref{eq:pointresponse}, their interference coefficient is
$C_{34}=f_3^*f_4 q_{34}(\widehat{\Is})$. Multiplying this coefficient
by the propagation and scan phase factors and adding the conjugate
term as in Eq.~\eqref{eq:scan} gives
\begin{align}
 D_{34}(\delta)&=D_{34,0}+2|f_3 f_4|q_{34}(\widehat{\Is})\cos\Delta,\nonumber\\
 D_{34,0}&=|f_3|^2+|f_4|^2,\qquad
 \Delta=\delta+k(\nvec_4-\nvec_3)\cdot\mathbf r+\arg(f_3^*f_4).
 \label{eq:testscan}
\end{align}
The extrema of a full scan are $D_{34,0}\pm2|f_3f_4|
|q_{34}(\widehat{\Is})|$. Their difference divided by their sum yields
\begin{equation}
 \mathcal V_{34}=\frac{2|f_3 f_4|}{|f_3|^2+|f_4|^2}
                 |q_{34}(\widehat{\Is})| .
 \label{eq:visibility}
\end{equation}
Equation~\eqref{eq:visibility} predicts the visibility under the
common-axis hypothesis. The scan maximum and minimum for beams 3 and 4
give the measured visibility directly, without this hypothesis.
Since beams 1 and 2 alone fix the axis, comparing the two values at
a known intensity ratio independently tests the predicted overlap
magnitude $|q_{34}|$.
Section~\ref{sec:visibility-measurement} discusses the limits of this test.

To predict the visibility, take either unit representative of the axis
determined from the polarization lines of beams 1 and 2. Substitute it
and the known propagation directions $\nvec_3,\nvec_4$ into
Eq.~\eqref{eq:overlap} to obtain $q_{34}$. Reversing the representative
reverses both test-beam polarization vectors, so the signed overlap
itself is unchanged. Next, block one test beam at a time and measure
the single-beam intensities $D_j=|f_j|^2$ at the same detector. In
terms of their ratio $\rho=D_4/D_3$, Eq.~\eqref{eq:visibility} gives
\[
 \mathcal V_{34}=\frac{2\sqrt{\rho}}{1+\rho}\,|q_{34}|.
\]
For equal intensities the predicted visibility is simply $|q_{34}|$.
These measurements determine the prediction before the two-beam scan.
In Eq.~\eqref{eq:testscan} the relative input phase $\arg(f_3^*f_4)$
enters additively with $\delta$. For $q_{34}\ne0$, changing this input
phase between scans shifts the peak along the $\delta$ axis. If the phase
is stable during each full scan, the maximum and minimum intensities,
and hence the visibility, are independent of its value.

\subsection{An explicit four-beam geometry}
\label{sec:four-beam-geometry}

Choose the propagation directions in laboratory $(x,y,z)$ coordinates
as
\begin{equation}
 \begin{aligned}
 \nvec_1&=(0,0,1), &\nvec_2&=(0,1/2,\sqrt3/2),\\
 \nvec_3&=(0,1,1)/\sqrt2, &\nvec_4&=(0,-1,1)/\sqrt2 .
 \end{aligned}
 \label{eq:fourrays}
\end{equation}
Suppose beams 1 and 2 give the lines represented by
$\mathbf e_1=(0,-1,0)$ and $\mathbf e_2=(-1,-\sqrt3,1)/\sqrt5$.
Their cross product and its norm are
\begin{equation}
 \mathbf e_1\times\mathbf e_2=\frac{(-1,0,-1)}{\sqrt5},
 \qquad |\mathbf e_1\times\mathbf e_2|=\sqrt{\frac25}.
 \label{eq:axisexample}
\end{equation}
The cross product in Eq.~\eqref{eq:axisexample} is nonzero, so the
measured polarization lines of beams 1 and 2 determine a unique common
normal. Normalizing their cross product gives $(-1,0,-1)/\sqrt2$. Since
the axis is unoriented, we may choose $\widehat{\Is}=(1,0,1)/\sqrt2$
as its unit representative. To check the regularity of this axis
for all four beams, put
$p_j=\widehat{\Is}\cdot\nvec_j$ and $d_j=\sqrt{1-p_j^2}$.
Substitution of the directions in Eq.~\eqref{eq:fourrays} gives
\[
 (p_1,p_2,p_3,p_4)
 =\left(\frac{1}{\sqrt2},\sqrt{\frac38},\frac12,\frac12\right),\qquad
 (d_1,d_2,d_3,d_4)
 =\left(\frac{1}{\sqrt2},\sqrt{\frac58},\frac{\sqrt3}{2},\frac{\sqrt3}{2}\right).
\]
All four $d_j$ are positive. The axis inferred from beams 1 and 2
by Eq.~\eqref{eq:axis} is therefore the unique candidate for a common
unoriented Stratton axis of the four beams. Its chosen unit
representative defines an ordered transverse frame for each beam.
The unit representatives chosen above give $h_{12}=\sqrt{3/5}$.
The calibration lines determine only $|h_{12}|$, which gives
$s_2\simeq0.475$ in Eq.~\eqref{eq:axisgram}.

Hold this axis fixed and suppose that beams 3 and 4 also obey the
preparation rule of Eq.~\eqref{eq:family}. In their respective frames
they then share the Jones ray spanned by $\xi=(0,1)^{\mathsf T}$.
For the chosen axis representative, this hypothesis predicts the
laboratory unit polarization vectors
\[
 \vv_{\widehat{\Is}}(\nvec_3)=\frac{(-1,-1,1)}{\sqrt3},\qquad
 \vv_{\widehat{\Is}}(\nvec_4)=\frac{(1,-1,-1)}{\sqrt3}.
\]
Their dot product gives the predicted signed polarization overlap
$(-1+1-1)/3=-1/3$. The two propagation directions are orthogonal,
$\nvec_3\cdot\nvec_4=0$, and their projections on the chosen axis
representative are $p_3=p_4=1/2$. Equation~\eqref{eq:overlap} thus
gives the same prediction,
\[
 q_{34}=\frac{\nvec_3\cdot\nvec_4-p_3p_4}{d_3d_4}
 =\frac{0-(1/2)(1/2)}{(\sqrt3/2)^2}=-\frac13 .
\]
The negative sign reverses the cosine term in Eq.~\eqref{eq:testscan},
so the scan reaches its maximum at $\cos\Delta=-1$. The visibility
depends on the magnitude of this term. For test beams of equal intensity
and full mutual coherence, the intensity factor in
Eq.~\eqref{eq:visibility} is unity, and the predicted ideal fringe
visibility is $\mathcal V_{34}=|q_{34}|=1/3$.

Consider a series of preparations with $\Is(\eta)=\sin\eta\,\ex+\cos\eta\,\ez$
and $0<\eta\leq\pi/2$. The four propagation directions, the detector
position, and its response are fixed throughout. Before the scan phase is applied, each beam has
the same input Jones column $f_j(0,1)^{\mathsf T}$ at every setting,
expressed in the frame generated by $\Is(\eta)$. Thus the laboratory
amplitudes in Eq.~\eqref{eq:family} depend on $\eta$ through the
polarization vectors $\vv_{\Is(\eta)}(\nvec_j)$.

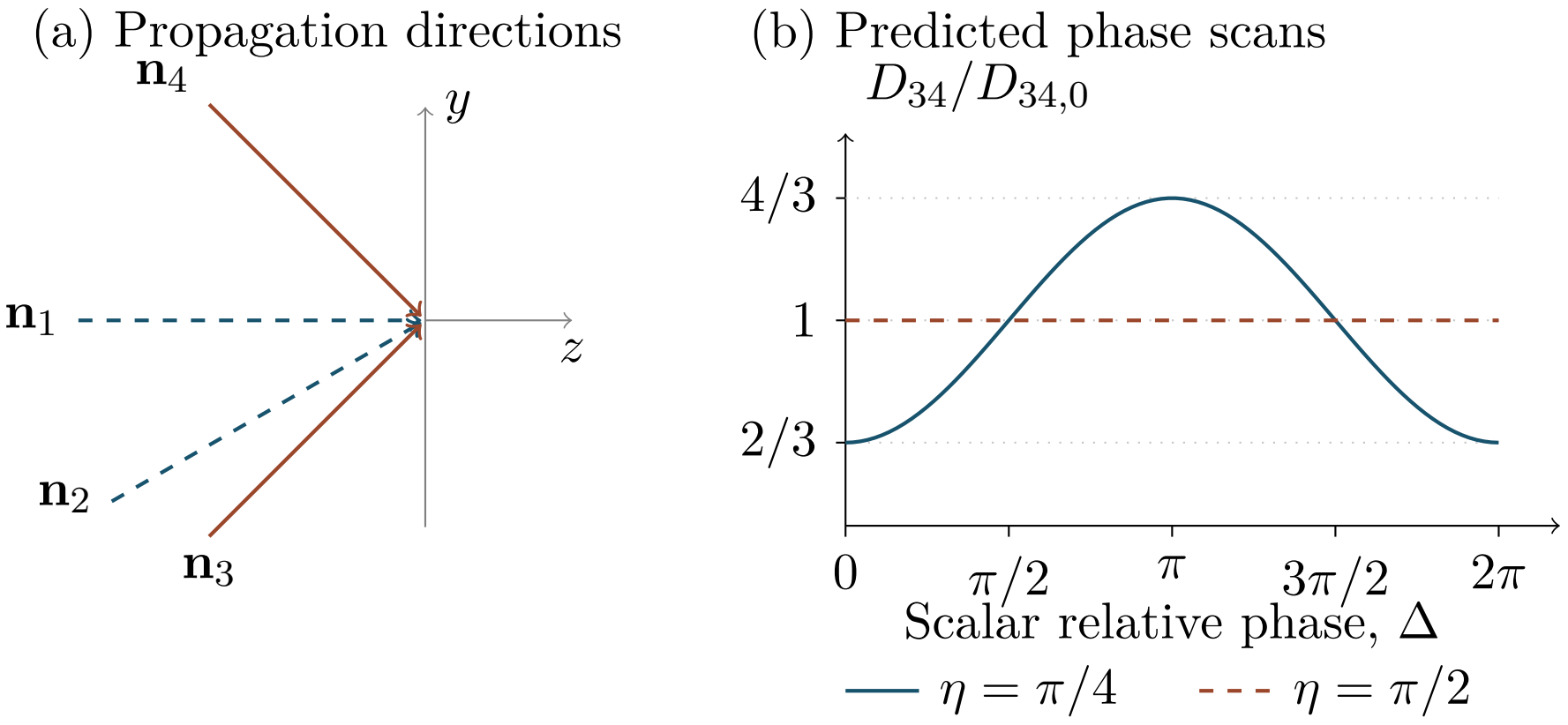
\begin{figure}[htbp]
\centering
\begin{tikzpicture}[font=\small]
 \begin{scope}[x=1cm,y=1cm]
  \node[anchor=west] at (-3.1,2.15) {(a) Propagation directions};
  \draw[->,gray] (0,0)--(1.1,0) node[below,black] {$z$};
  \draw[->,gray] (0,-1.55)--(0,1.60) node[right,black] {$y$};
  \draw[->,firstscan,dashed,thick] (-2.6,0)--(-.03,0);
  \draw[->,firstscan,dashed,thick] (-2.35,-1.357)--(-.03,-.017);
  \draw[->,secondscan,thick] (-1.62,-1.62)--(-.03,-.03);
  \draw[->,secondscan,thick] (-1.62,1.62)--(-.03,.03);
  \node[left] at (-2.6,0) {$\nvec_1$};
  \node[left] at (-2.35,-1.33) {$\nvec_2$};
  \node[below] at (-1.62,-1.62) {$\nvec_3$};
  \node[above left] at (-1.62,1.57) {$\nvec_4$};
 \end{scope}
 \begin{scope}[shift={(3.15,0)},x=1.02cm,y=2.75cm]
  \node[anchor=west] at (-.85,.78) {(b) Predicted phase scans};
  \draw[->] (0,-.56)--(5.25,-.56);
  \draw[->] (0,-.56)--(0,.51) node[above right] {$D_{34}/D_{34,0}$};
  \foreach \x/\lab in {0/0,1.2/{\pi/2},2.4/{\pi},3.6/{3\pi/2},4.8/{2\pi}}{
   \draw (\x,-.56)--(\x,-.59) node[below] {$\lab$};}
  \foreach \y/\lab in {-.333333/{2/3},0/1,.333333/{4/3}}{
   \draw[gray!45,dotted] (0,\y)--(4.8,\y);
   \draw (0,\y)--(-.07,\y) node[left] {$\lab$};}
  \draw[firstscan,thick,samples=90,domain=0:4.8] plot (\x,{-cos(75*\x)/3});
  \draw[secondscan,thick,dashed] (0,0)--(4.8,0);
  \node at (2.4,-.83) {Scalar relative phase, $\Delta$};
  \draw[firstscan,thick] (0,-1.01)--(.54,-1.01) node[right,black] {$\eta=\pi/4$};
  \draw[secondscan,thick,dashed] (2.60,-1.01)--(3.14,-1.01) node[right,black] {$\eta=\pi/2$};
 \end{scope}
\end{tikzpicture}
\caption{Four-beam test of a common Stratton axis. (a) All wave
vectors lie in the $yz$ plane. The dashed arrows mark the propagation
directions of beams 1 and 2. Separate linear-analyzer measurements on
these beams give the two polarization lines used to determine the axis.
Only beams 3 and 4 (solid arrows) illuminate the detector during the
test. (b) Predicted scans for the indicated source
settings, at equal test-beam intensities and full mutual coherence,
for an isotropic electric point detector.
The phase $\Delta$ includes the phase applied to beam 4. The signal
is normalized by the sum of the separate test-beam signals.}
\label{fig:axistest}
\end{figure}

For beams 1 and 2 prepared according to Eq.~\eqref{eq:family}, the
unit polarization vectors in beam order $1,2$ have the nonzero cross
product $-\Is(\eta)/\sqrt{1+3\sin^2\eta}$. If their polarization
lines are measured separately without error at each setting,
Eq.~\eqref{eq:axis} gives
\[
 [\widehat{\Is}(\eta)]=[\Is(\eta)] .
\]
The candidate axis thus coincides with the axis spanned by the preparation
vector. No polarization data from beams 3 and 4 enter this inference. Hold the
axis fixed and assume the same preparation rule for beams 3 and 4. Their directions
and single-beam intensities then determine the predicted visibility.
The two test directions are orthogonal and each has projection $\cos\eta/\sqrt2$
on $\Is(\eta)$, so both normalization factors are
$\sqrt{1-\cos^2\eta/2}$. For equal intensities and full mutual
coherence, Eqs.~\eqref{eq:overlap} and \eqref{eq:visibility} give
\begin{equation}
 \mathcal V_{34}(\eta)=
 \left|\frac{-\cos^2\eta/2}{1-\cos^2\eta/2}\right|
 =\frac{\cos^2\eta}{2-\cos^2\eta}.
 \label{eq:viseta}
\end{equation}
Equation~\eqref{eq:viseta} and figure~\ref{fig:axistest}(b) give the
ideal predictions of the common-axis hypothesis. To test them, block
beams 1 and 2. At fixed $\eta$, varying $\delta$ on beam 4 scans the
relative phase $\Delta$ in Eq.~\eqref{eq:testscan}. Since the signed
overlap multiplying $\cos\Delta$ is nonpositive, the normalized signal is
\[
 \frac{D_{34}(\Delta;\eta)}{D_{34,0}}=1-\mathcal V_{34}(\eta)\cos\Delta .
\]
At $\eta=\pi/4$ the overlap is $-1/3$, so the signal ranges from
$2/3$ to $4/3$. At $\eta=\pi/2$ the two test polarizations are
orthogonal. Their interference term vanishes, and the normalized
signal stays at one throughout the scan. As $\eta\to0^+$,
Eq.~\eqref{eq:viseta} gives $\mathcal V_{34}\to1$. Unity is a limiting
value for this four-beam family because at $\eta=0$ the axis is parallel
to $\nvec_1=\ez$ and the transverse frame of beam 1 is undefined.

How stable is the determination of the axis in this limit?
Let $\mathbf e_1$ and $\mathbf e_2$ now be unit representatives of the
polarization lines of beams 1 and 2 at each setting $\eta$. The cross product calculated above gives
$|\mathbf e_1\times\mathbf e_2|^2=1/(1+3\sin^2\eta)$.
Since $|h_{12}|^2=1-|\mathbf e_1\times\mathbf e_2|^2$,
it follows from Eq.~\eqref{eq:axisgram} that as $\eta\to0^+$,
\[
 |h_{12}|=\frac{\sqrt3\sin\eta}{\sqrt{1+3\sin^2\eta}}\longrightarrow0,
 \qquad s_2=\sqrt{1-|h_{12}|}\longrightarrow1 .
\]
The two polarization lines approach orthogonality. The factor
$1/s_2$ in the error bound of Eq.~\eqref{eq:axiserror} therefore
approaches its minimum value of unity.

At the same time, the axis approaches the propagation direction
$\nvec_1=\ez$ of beam~1. Since $\Is(\eta)\times\nvec_1=-\sin\eta\,\ey$,
we have $d_1=\sin\eta\to0$. Equation~\eqref{eq:axes} gives
$\vv_{\Is(\eta)}(\nvec_1)=-\ey$ for every $\eta>0$ along this path.
If $\Is$ approached $\ez$ in the $yz$ plane with a positive $y$
component, the same equation would give $\ex$. Thus, even as the
conditions for determining the axis become optimal, the transverse
frame of beam~1 approaches a singularity. At $\Is=\ez$ the axis
and $\nvec_1$ no longer determine a unique transverse direction.

\subsection{Finite detector response and what the test establishes}
\label{sec:visibility-measurement}

What can we learn from the interference of beams 3 and 4 without
assuming that they obey the preparation rule in Eq.~\eqref{eq:family}?
Let $\mathbf e_j$ be either real unit representative of the actual
polarization line of beam $j$, with $\mathbf e_j\cdot\nvec_j=0$,
and let $f_j$ be the corresponding complex amplitude. On adding the
phase $\delta$ to beam 4, we have
\[
 \Ev_{34}(\mathbf r,\delta)
 =f_3\mathbf e_3 e^{ik\nvec_3\cdot\mathbf r}
 +f_4\mathbf e_4 e^{ik\nvec_4\cdot\mathbf r+i\delta}.
\]
It follows from Eq.~\eqref{eq:pointresponse} that the interference
coefficient is $f_3^*f_4(\mathbf e_3\cdot\mathbf e_4)$.

For a finite detector with isotropic electric response, let
$w(\boldsymbol\xi)\geq0$ be its spatial response normalized to unit
integral, with
$\boldsymbol\xi$ measured from the detector center. Take the envelopes
and polarization vectors to be uniform over the sampled region. The
interference factor across the detector acquires the phase
$\mathbf K_{34}\cdot\boldsymbol\xi$, where
$\mathbf K_{34}=k(\nvec_4-\nvec_3)$. Integrating the complex cross term
therefore multiplies it by
\begin{equation}
 \Gamma_{34}=\int w(\boldsymbol\xi)
        e^{i\mathbf K_{34}\cdot\boldsymbol\xi}\,\dd^3\xi .
 \label{eq:spatialresponse}
\end{equation}
For stationary scalar fluctuations with fixed polarization lines,
write $P_j=\langle |f_j|^2\rangle$ for the separate mean signals and
$\mu_{34}=\langle f_3^*f_4\rangle/\sqrt{P_3P_4}$ for the complex degree
of mutual coherence. At each applied phase $\delta$, time averaging
replaces $f_3^*f_4$ in the cross term by $\sqrt{P_3P_4}\,\mu_{34}$,
which includes the relative input phase. Spatial averaging preserves
the uniform single-beam terms because $\int w\,\dd^3\xi=1$, while the
phase variation across the detector gives the factor $\Gamma_{34}$ in
the cross term. It follows from Eq.~\eqref{eq:spatialresponse} that
for a detector centered at $\mathbf r_0$ the coefficient of
$e^{i(\delta+\mathbf K_{34}\cdot\mathbf r_0)}$ in the averaged signal is
$\sqrt{P_3P_4}\,(\mathbf e_3\cdot\mathbf e_4)\mu_{34}\Gamma_{34}$.
Adding the complex conjugate term gives a modulation amplitude
equal to twice the modulus of this coefficient. Dividing by the
mean signal $P_3+P_4$ gives the visibility of a full scan,
\begin{equation}
 \mathcal V_{34}^{\rm obs}
 =\frac{2\sqrt{P_3P_4}}{P_3+P_4}\,
   |\mu_{34}\Gamma_{34}|\,|\mathbf e_3\cdot\mathbf e_4| .
 \label{eq:measvis}
\end{equation}
Equation~\eqref{eq:measvis} does not assume a common axis. If the
factor multiplying $|\mathbf e_3\cdot\mathbf e_4|$ is nonzero and
independently calibrated, the measured visibility gives the actual
overlap magnitude.

Suppose now that beams 3 and 4 obey Eq.~\eqref{eq:family} for the
axis determined from beams 1 and 2. Then
$\mathbf e_j=s_j\vv_{\widehat{\Is}}(\nvec_j)$, where $s_j=\pm1$
for $j=3,4$. Taking the scalar product and using
Eq.~\eqref{eq:overlap}, we obtain the prediction
\[
 |\mathbf e_3\cdot\mathbf e_4|
 =|s_3s_4 q_{34}(\widehat{\Is})|
 =|q_{34}(\widehat{\Is})| .
\]
Reversing either representative and its corresponding $f_j$ changes
the signs of both $\mathbf e_3\cdot\mathbf e_4$ and $\mu_{34}$,
leaving their product unchanged. With the unit vectors and complex
weights of Eq.~\eqref{eq:testfield} and
$q_{34}=q_{34}(\widehat{\Is})$, the predicted mean signal is
\[
 \overline D_{34}(\delta)=P_3+P_4+2\sqrt{P_3P_4}\,\operatorname{Re}\!\left[q_{34}\mu_{34}\Gamma_{34}e^{i(\delta+\mathbf K_{34}\cdot\mathbf r_0)}\right].
\]
The modulation amplitude over a full scan is
$2\sqrt{P_3P_4}\,|q_{34}\mu_{34}\Gamma_{34}|$. Dividing by the
mean level $P_3+P_4$, we obtain the visibility predicted by the
common-axis hypothesis for the finite detector,
\begin{equation}
 \mathcal V_{34}^{\rm pred}
  =\frac{2\sqrt{P_3P_4}}{P_3+P_4}\,
     |\mu_{34}\Gamma_{34}|\,|q_{34}(\widehat{\Is})| .
 \label{eq:reduced}
\end{equation}
Suppose the inferred axis in section~\ref{sec:four-beam-geometry} coincides with the
preparation axis. For equal intensities, full mutual coherence and
an ideal point detector, Eq.~\eqref{eq:reduced} then reduces to
Eq.~\eqref{eq:viseta}.
Beams 1 and 2 alone fix the candidate axis [Eq.~\eqref{eq:axis}].
With this axis, Eq.~\eqref{eq:overlap} predicts $|q_{34}(\widehat{\Is})|$
from the directions of beams 3 and 4. Their scan measures
$\mathcal V_{34}^{\rm obs}$ without using the axis. With the nonzero
factor in Eq.~\eqref{eq:measvis} independently calibrated, comparison
with $\mathcal V_{34}^{\rm pred}$ in Eq.~\eqref{eq:reduced} tests
only whether $|\mathbf e_3\cdot\mathbf e_4|$ has the predicted value.

In Eq.~\eqref{eq:fourrays}, the magnitude of $\mathbf K_{34}$ is
$\sqrt2\,k$, giving a fringe period $\lambda/\sqrt2$ along the
difference wave vector, with $\lambda=2\pi/k$. For the equally intense
test beams in figure~\ref{fig:axistest}(b), $q_{34}=-1/3$ at $\eta=\pi/4$,
so Eq.~\eqref{eq:reduced} predicts $\mathcal V_{34}^{\rm pred}=|\mu_{34}\Gamma_{34}|/3$.
One way to calibrate the factor multiplying $|\mathbf e_3\cdot\mathbf e_4|$
in Eq.~\eqref{eq:measvis} is to measure the single-beam intensity ratio,
the mutual coherence, and the detector's spatial response separately,
accounting for any polarization transfer in the detection optics.

At $\eta=\pi/2$ the predicted overlap is zero, giving a flat scan.
Loss of mutual coherence or averaging over many fringes can also
suppress modulation for beams with nonzero overlap. One can check
the sensitivity at this setting by preparing both test beams with their
polarization lines along $\ex$, which is transverse to both propagation
directions. These parallel lines give an overlap magnitude $|q_{\rm control}|=1$.
This control also provides a calibration through the same optical paths.
When the test and control scans have the same single-beam intensity ratio,
mutual coherence, and effective detector response, the factor multiplying
the overlap magnitude in Eq.~\eqref{eq:measvis} is the same for both.
If the control fringe is resolved, dividing the measured test visibility
by the measured control visibility therefore gives the test beams'
overlap magnitude for comparison with the prediction
$|q_{34}(\widehat{\Is})|$.
For the equal beam intensities in this example the expected control
visibility is $|\mu_{34}\Gamma_{34}|$. A flat test scan with a resolved
control fringe supports orthogonality to the precision set by the
control contrast and the uncertainty in the measured test visibility.

With these calibrations, a discrepancy exceeding the combined uncertainties
in the axis, calibration, and visibility measurement can rule out the
shared preparation rule for the tested beams.
If the common factor in Eqs.~\eqref{eq:measvis} and
\eqref{eq:reduced} is nonzero and independently calibrated,
agreement of the two visibilities within these uncertainties
supports only the predicted overlap magnitude $|q_{34}|$.
At $\eta=\pi/4$, the predicted test pair and the alternative
transverse pair $(1,0,0)$ and $(-1,2,2)/3$ both have signed overlap
$-1/3$. The listed alternative unit polarization vector for beam 3 has
projection $+1/\sqrt2$ on the chosen axis representative $(1,0,1)/\sqrt2$.
This nonzero projection violates the orthogonality condition in
Eq.~\eqref{eq:criterion}. Agreement in visibility is thus necessary
but not sufficient for beams 3 and 4 to obey the common-axis
preparation rule of Eq.~\eqref{eq:family}.

Hold fixed the candidate axis $[\widehat{\Is}]$ obtained from beams
1 and 2 by Eq.~\eqref{eq:axis}, and measure the polarization lines of
beams 3 and 4 separately. The first two lines are perpendicular to
the axis by construction. If the other two are also perpendicular to it
and the axis is regular in all four directions, Eq.~\eqref{eq:criterion}
confirms the common Jones ray spanned by $\xi=(0,1)^{\mathsf T}$ in
its frames [Eq.~\eqref{eq:family}]. In practice, check
that $|\mathbf e_j\cdot\widehat{\Is}|$ is consistent with zero for each
$j=3,4$, allowing for the uncertainties in the axis and the measured line.

\section{Using a common Stratton axis to reinterpret polarization effects in curl-generated modes and four-beam lithography}
\label{sec:precedents}

Equation~\eqref{eq:family} shows how a common Stratton axis fixes the
polarization lines of plane waves traveling in different directions.
In the transverse-electric (TE) modes constructed by Volke-Sep\'ulveda
and Ley-Koo~\cite{Volke}, the fixed vector in the curl spans the common
unoriented axis. For the Bessel seed considered below, the coherent
sum of the plane waves gives an azimuthally polarized field. In the all-TE
four-beam configuration of Wang \emph{et al.}~\cite{Wang}, the line
normal to the sample surface serves as the common axis.
The resulting polarization overlaps determine which beam pairs
interfere in the calculated intensity pattern that the authors compared
with the measured silicon surface morphology.

\subsection{A fixed axis in the curl construction}

Let $\Psi$ satisfy the scalar Helmholtz equation
$(\nabla^2+k^2)\Psi=0$ and let $\Iv$ be a constant real unit vector.
Then $\Ev=\nabla\times(\Iv\Psi)=\nabla\Psi\times\Iv$ is
perpendicular to $\Iv$ at every point. It is divergence free, and the
curl commutes with $\nabla^2+k^2$, so $\Ev$ satisfies the vector
Helmholtz equation. Volke-Sep\'ulveda and Ley-Koo use this field as
$\mathbf M$ and define $\mathbf N=k^{-1}\nabla\times\mathbf M$.
With $\Iv=\ez$ along the propagation axis, $\mathbf M$ and $\mathbf N$
are the electric fields of their transverse-electric (TE) and
transverse-magnetic (TM) modes, respectively~\cite{Stratton,Volke}.

For a scalar Fourier term $g_j e^{ik\nvec_j\cdot\mathbf r}$, the
gradient supplies $ik\nvec_j$ and the cross product with $\Iv$ fixes
the electric polarization. On directions regular for $\Iv$ this gives
\begin{equation}
 \Fv_j=ikg_j\,\nvec_j\times\Iv
      =-ikd_{\Iv}(\nvec_j)g_j\,\vv_{\Iv}(\nvec_j),\qquad
 f_j=-ikd_{\Iv}(\nvec_j)g_j .
 \label{eq:curl}
\end{equation}
The coefficient $f_j$ in Eq.~\eqref{eq:curl} is the complex weight in
Eq.~\eqref{eq:family}, so every nonzero component has its polarization
line along $\Iv\times\nvec_j$, perpendicular to the unoriented axis
$[\Iv]$ spanned by the prescribed vector $\Iv$.
Volke-Sep\'ulveda and Ley-Koo~\cite{Volke} define $\mathbf M$ using
the constant vector $\hat{\mathbf a}$ in their Eq.~(4) and, for
$\hat{\mathbf a}=\ez$, identify $\mathbf E_{\rm TE}=\mathbf M$ in
their Eq.~(12). Our Eq.~\eqref{eq:curl} gives the Fourier amplitudes
of this construction with $\Iv=\hat{\mathbf a}$. Each nonzero amplitude
is a complex multiple of $\vv_{\Iv}(\nvec_j)$, so its polarization line
lies along $\Iv\times\nvec_j$. The line spanned by the fixed vector
$\Iv$ is therefore the common unoriented Stratton axis of our
Eq.~\eqref{eq:family}. In their respective transverse frames, all
nonzero plane-wave components share the Jones ray spanned by
$\xi=(0,1)^{\mathsf T}$. Since $\xi_1=0$, the axial projection
formula of section~\ref{sec:fourier-basis} gives $\Iv\cdot\Fv_j=0$ for every component
and hence $\Iv\cdot\Ev(\mathbf r)=0$ everywhere. This common Jones
ray thus explains in momentum space the orthogonality obtained
directly from the curl $\Ev=\nabla\Psi\times\Iv$.
With the seed held fixed, reversing the vector
reverses the complex electric field while preserving each plane wave's
polarization line and the intensity distribution. Reversing both the
vector and the seed reproduces the original field.

Keeping the scalar seed $\Psi$ fixed leaves every spectral coefficient
$g_j$ unchanged. When the Stratton vector changes from $\Iv$ to $\Iv'$, the
transverse projection length $d_{\Iv}(\nvec_j)=|\Iv\times\nvec_j|$ in
Eq.~\eqref{eq:curl} generally changes by a different amount for each
direction. On directions regular in both frames, the ratio of the new
length to the old one is positive. This ratio
rescales each nonzero Jones weight $f_j$, generally changing its
modulus while preserving its phase. To keep the full complex Jones
column $f_j(0,1)^{\mathsf T}$ the same in the two preparation frames,
choose $g'_j=f_j/[-ikd_{\Iv'}(\nvec_j)]$ for each populated direction
to compensate for the change in projection length.

Choose $\Iv=\ez$ as the unit representative of the $z$ axis and take
the axisymmetric seed $\Psi=J_0(KR)e^{ik_z z}$,
where $R$ is the cylindrical radius, $K>0$, and $K^2+k_z^2=k^2$.
The plane waves in the angular spectrum of this seed have the same
longitudinal wave number $k_z$ and the same transverse wave number
$K$. Their wave vectors thus lie on a cone about the $z$ axis.
Let $g(\varphi)$ and $f(\varphi)$ denote the scalar and Jones weights
per unit azimuth $\varphi$ on the cone.
For this fixed seed, all propagation directions on the cone make the
same angle with $\ez$, so the transverse projection length is independent
of azimuth and the curl multiplies the equal complex seed weights by the
same factor $-iK$, giving equal Jones weights. From Eq.~\eqref{eq:curl} we have
\[
 d_{\ez}(\nvec)=|\ez\times\nvec|=\frac{K}{k},\qquad
 f(\varphi)=-ikd_{\ez}(\nvec)g(\varphi)=-iK g(\varphi).
\]
By axial symmetry the $J_0$ seed has the same complex weight
$g(\varphi)$ at every azimuth. Since the curl multiplies all these
weights by the same factor $-iK$, the plane waves of the electric
field have equal complex Jones weights in their respective frames.

The axial derivative drops out of the cross product, and the radial
derivative contributes along $\mathbf e_R\times\ez=-\mathbf e_\phi$.
Radial differentiation gives $\partial_R J_0(KR)=-KJ_1(KR)$, so
\[
 \nabla\Psi\times\ez=-(\partial_R\Psi)\mathbf e_\phi
 =KJ_1(KR)e^{ik_z z}\mathbf e_\phi .
\]
In their Eqs.~(9a)--(9c), Ornigotti and Aiello~\cite{Ornigotti} give
the co-rotating electric field with a single azimuthal component,
$k^2J_1(K_0R)e^{ik_z z}$. For \mbox{$K_0=K$}, multiplying our seed
by the constant $k^2/K$ reproduces their field.
Ornigotti and Aiello construct a Hertz vector potential from the
$m=\pm1$ scalar Bessel modes and take its double curl in their
Eq.~(6a), while we obtain the same electric field by taking a single
curl of the $J_0$ seed multiplied by the chosen unit vector $\ez$.

In the angular spectrum, the common unoriented $z$ axis fixes the
polarization line of each plane wave with direction $\nvec$ along
$\ez\times\nvec$, tangent to the circle of directions on the cone.
At any observation point off the axis, two directions at opposite azimuthal
offsets from the observation azimuth have equal propagation phases.
In the coherent sum their radial components cancel pairwise and their
azimuthal components add. The resulting electric field is tangent to a
circle about the $z$ axis wherever it is nonzero.

\subsection{The all-TE four-beam pattern}

In the all-TE configuration of Wang \emph{et al.}~\cite{Wang}, take the
silicon surface as the $xy$ plane. The surface normal belongs to every
plane of incidence. The TE electric field of each beam is perpendicular to its plane
of incidence, so the four polarization lines all lie perpendicular to
the surface normal. The normal line therefore supplies the common
unoriented Stratton axis. Choose the unit representative $\Iv=-\ez$
to match Wang's polarization signs. For each obliquely incident beam the
polarization line lies along $\Iv\times\nvec_j$.
For a common incidence angle $0<\theta<\pi/2$, write $s=\sin\theta$
and $b=\cos\theta$. Then $\nvec_j=(s\cos\phi_j,s\sin\phi_j,-b)$ and
$d_{\Iv}(\nvec_j)=s>0$. Normalizing the cross product as in our
Eq.~\eqref{eq:axes} gives $\vv_j=\sin\phi_j\ex-\cos\phi_j\ey$.
For the successive azimuths $0,\pi/2,\pi,3\pi/2$ the directions and
polarizations are
\begin{equation}
 \begin{aligned}
 (\nvec_1,\nvec_2,\nvec_3,\nvec_4)
     &=\big((s,0,-b),(0,s,-b),(-s,0,-b),(0,-s,-b)\big),\\
 (\vv_1,\vv_2,\vv_3,\vv_4)
     &=(-\ey,\ex,\ey,-\ex),\qquad
       \vv_j=\vv_{\Iv}(\nvec_j).
 \end{aligned}
 \label{eq:wangvectors}
\end{equation}
These signed polarization vectors agree with the electric field directions
in Eq.~(6) of Wang \emph{et al.}~\cite{Wang} and Eq.~(5.1) of
Wang's thesis~\cite{WangThesis}.

The four fields have the form of Eq.~\eqref{eq:family} and share the
Jones ray spanned by $\xi=(0,1)^{\mathsf T}$. The local frames map this
same $\xi$ to the four laboratory vectors in Eq.~\eqref{eq:wangvectors},
as in section~\ref{sec:visibility-prediction}. Their signed overlap is
$q_{ij}=\vv_i\cdot\vv_j=\cos(\phi_i-\phi_j)$.
Adjacent azimuths on the circle give orthogonal polarizations.
Opposite azimuths give parallel polarization lines and antiparallel
unit vectors. Reversing the axis representative reverses all four
vectors and preserves their dot products, which are
\begin{equation}
 q_{12}=q_{14}=q_{23}=q_{34}=0,\qquad
 q_{13}=q_{24}=-1 .
 \label{eq:wangoverlaps}
\end{equation}
Assume that the incident plane waves have a common $k$, are mutually
coherent, and have equal complex weights $f_j=A$ in these frames.
With the electric intensity convention of Eq.~\eqref{eq:pointresponse},
each wave contributes $|A|^2$. The interference coefficient for
pair $i,j$ is $f_i^*f_j q_{ij}=|A|^2q_{ij}$, as in
Eq.~\eqref{eq:coefficient}. Multiplying this coefficient by its
propagation phase factor and adding the complex conjugate gives
\begin{equation}
 D(\mathbf r)=|A|^2
 \left\{4+2\sum_{i<j}q_{ij}
       \cos\!\left[k(\nvec_j-\nvec_i)\cdot\mathbf r\right]\right\}.
 \label{eq:wangsum}
\end{equation}
The four zero overlaps in Eq.~\eqref{eq:wangoverlaps} remove the
corresponding cross terms in Eq.~\eqref{eq:wangsum}. Only
beams 1 and 3 and beams 2 and 4 contribute pair terms, each with
$q_{ij}=-1$. Their wave-vector differences are
$k(\nvec_3-\nvec_1)=-2ks\ex$ and $k(\nvec_4-\nvec_2)=-2ks\ey$,
respectively. Since the cosine is even, the intensity in the sample
plane becomes
\begin{equation}
 D(x,y)=|A|^2\left[4-2\cos(2ksx)-2\cos(2ksy)\right].
 \label{eq:wang}
\end{equation}
Using the common Stratton axis, we thus recover the intensity distribution
given in Eq.~(7) of Wang \emph{et al.}~\cite{Wang} and Eq.~(5.2) of
Wang's thesis~\cite{WangThesis}.
The two wave-vector differences are perpendicular and have the same
magnitude $2ks$. The first pair thus modulates the intensity along $x$
and the second along $y$, both with period
$\Lambda=2\pi/(2ks)=\lambda/(2\sin\theta)$. At the origin all four
propagation phases coincide. Within each surviving pair the equal
complex weights multiply opposite polarization vectors, so the two
fields cancel and $D(0,0)=0$. The maxima occur where both cosines are
$-1$, at $x=(m+\tfrac12)\Lambda$ and $y=(n+\tfrac12)\Lambda$ for
integers $m,n$. They form a square lattice with spacing $\Lambda$, as
discussed in Sec.~5.2.1 of Wang's thesis~\cite{WangThesis}.

The micrograph in Fig.~4(a) of Wang \emph{et al.}~\cite{Wang}
shows dot structures on the silicon surface after all-TE irradiation.
For the same polarization configuration, Wang's thesis shows a
microcone array in Fig.~5.7 and superposes a simulated intensity map
on a micrograph in Fig.~5.10(a)~\cite{WangThesis}. Our Eq.~\eqref{eq:wang}
describes the incident intensity. Its bright and dark sites form
square lattices of the same period $\Lambda$, displaced by $\Lambda/2$
along both $x$ and $y$. The period and symmetry of the observed array
are compatible with either lattice. Assigning the tips to one lattice
requires locating them relative to the incident intensity pattern.

In both examples the common axis is given in advance.
Volke-Sep\'ulveda and Ley-Koo prescribe a unit vector and a scalar
seed to construct the field and calculate its energy density and
Poynting vector. In the all-TE experiment of Wang \emph{et al.}, the
sample normal fixes the axis for the intensity calculation. In the
four-beam test proposed in section~\ref{sec:axis}, the axis is initially
unknown. By Eq.~\eqref{eq:axis}, the two nonparallel polarization
lines of beams 1 and 2 determine the unique candidate for the common
unoriented axis. After checking its regularity for all four propagation
directions, we hold this axis fixed. Equations~\eqref{eq:overlap} and
\eqref{eq:visibility} then give the ideal fringe visibility from the
directions and single-beam intensities of beams 3 and 4. A calibrated
scan of these two beams alone would independently test the predicted
magnitude of their polarization overlap.

\section{Discussion and conclusions}

A constant Stratton vector orients the local transverse frames in which
the Jones function is specified. Its independence of $\nvec$ allows
projection along $\Iv$ to commute with coherent superposition for an
arbitrary Jones function [Eq.~\eqref{eq:axialfourier}]. When the waves
share a Jones ray in these frames, the common normalized column $\xi$
can also be taken outside the integral. The axial electric and magnetic
components then have the common factor $\Phi_{\Iv,f}$ in
Eq.~\eqref{eq:axialfactor}. Wherever this factor is nonzero, the
normalized coherency matrix identifies the ray and removes the scalar
factor carrying the spectral phases [Eq.~\eqref{eq:axialcoherency}].
Interference depends on the laboratory polarization overlap between
different directions, which involves both local frames. For a fixed
laboratory field, changing $\Iv$ is compensated by the inverse change
of Jones components [Eq.~\eqref{eq:passive}]. In each helicity subspace
this is a Berry gauge transformation [Eq.~\eqref{eq:berrygauge}], and
the interference coefficient is invariant.

Consider two preparations with fixed wave vectors and the same complete
complex Jones function, including the spectral phases, in their
respective frames [Eq.~\eqref{eq:active}]. Changing $\Iv$ then rotates
each laboratory electric amplitude by the signed angle $\chi_j$ between
the transverse projections, independently of the propagation factor
[Eqs.~\eqref{eq:transition} and \eqref{eq:labrotation}]. For two coherent
waves of helicity $\sigma$, wave $j$ acquires $e^{-i\sigma\chi_j}$.
This factor cancels in the coherency matrix of that wave. In the
nonzero interference coefficient $C=\Fv_1^\dagger\Fv_2$, the first
factor enters conjugated, so $\Delta\arg C=-\sigma(\chi_2-\chi_1)$
from the first preparation to the second [Eq.~\eqref{eq:phase}].
With a common calibrated zero for the phase $\delta$ applied to beam~2,
the fixed-point scan peak shifts by $+\sigma(\chi_2-\chi_1)$ modulo
$2\pi$ [Eq.~\eqref{eq:fringeshift}]. The reference scan of section~\ref{sec:phase-reference}
calibrates the change in differential phase shared by the signal and
reference. In the geometry of Eq.~\eqref{eq:phasegeometry}, equal
projection lengths for each wave give equal complex axial amplitudes
along the respective vectors before normalization at the same input
weights and scan phase.
Verifying this equality requires an optical phase reference coherent
across both preparations. The angle difference $\chi_2-\chi_1=\pi/2$
shifts the nearest bright fringe by $\Lambda/4$ at fixed $\delta$,
along $+\mathbf K$ for positive helicity and $-\mathbf K$ for negative
helicity.

For the linear preparation of Eq.~\eqref{eq:family}, the common
Jones ray is spanned by $\xi=(0,1)^{\mathsf T}$. At regular directions,
Eq.~\eqref{eq:axialmode} makes this condition equivalent to zero
axial electric projection for each beam. We therefore use separate
polarimetry on beams 1 and 2. When their polarization lines are
nonparallel, their common normal [Eq.~\eqref{eq:axis}] is the unique
candidate for a common unoriented axis, subject to regularity in all
four propagation directions. With the complex weights unspecified,
reversing the axis representative and all the weights together
preserves the laboratory amplitudes.

With the candidate axis fixed, the common-axis hypothesis gives the
laboratory unit polarization vectors of beams 3 and 4 and predicts
their signed overlap through Eq.~\eqref{eq:overlap}. In the geometry
of Eq.~\eqref{eq:fourrays}, $q_{34}=-1/3$ gives the ideal visibility
$1/3$ for equal intensities, full mutual coherence and point detection.
The scan of beams 3 and 4 alone gives the observed visibility
[Eq.~\eqref{eq:measvis}]. Its comparison with Eq.~\eqref{eq:reduced},
using a nonzero, independently calibrated factor for the intensity
ratio, mutual coherence and spatial response, tests the predicted
overlap magnitude independently of the measurements used to fix the
axis. The counterexample in section~\ref{sec:visibility-measurement} reproduces even the signed
overlap while violating the preparation rule. To establish that rule
for the four beams, test separately whether each of the two remaining
polarization lines is perpendicular to the fixed axis. With regularity
already checked, these two orthogonality conditions complete the
criterion in Eq.~\eqref{eq:criterion}.

Hu and Li describe optical rotation by comparing the field of a single
monochromatic wave at the entrance to a homogeneous chiral medium
with its field at depth $z$~\cite{HuLi2023}. Using the construction in
section~\ref{sec:passive} for one fixed propagation direction, we can
specify their rotating frame by the azimuth $\alpha(z)$ of its
transverse representative, measured from
the same laboratory direction at every depth. The rotation from the
entrance frame to the frame at $z$ is then
$\phi(z)=\alpha(z)-\alpha(0)$. The common propagation factor is
$e^{ik_{\rm m}z}$, where $k_{\rm m}$ is the wavenumber in the medium.
After this factor is taken out, the Jones components in the rotating frame
retain their entrance values. The rotation law therefore gives a
circular component of helicity $\sigma$ the phase factor
$e^{-i\sigma\phi(z)}$ in the entrance frame. In their model the
material propagation law gives $\phi(z)=\tau z$ and determines the
rotation per unit length $\tau$ at the frequency of the wave.

The Stratton vector thus relates the polarization specified in local
frames to the laboratory field across the angular spectrum. The
two-wave test probes the effect of changing the vector at fixed complex
Jones data. The four-beam test probes a polarization relation predicted
from an axis inferred from the field. Section~\ref{sec:precedents}
illustrates the complementary use of a prescribed axis to account
for polarization relations in given configurations.

\ack{%
\noindent\textbf{AI use disclosure}\par
We used OpenAI Codex during the research and preparation of this article. It assisted with
the axial field projection and coherency-matrix derivations, the design
of the phase-reference procedure for the two-wave interference test,
and the development of the four-beam visibility test and its
counterexample. It also assisted with comparisons with earlier work, 
drafting and revising portions of the manuscript, and writing the TikZ code for figures 1 and 2.

The two authors jointly performed an independent recalculation of
both interference examples and checked figures 1 and 2 against the
specified beam geometries and analytical predictions. They also
critically reviewed the remaining AI-assisted derivations and physical
interpretations during the section-by-section revision. Both authors take responsibility for the
accuracy, originality, and integrity of the final article.}

\section*{Conflict of interest}
The authors declare no conflicts of interest.

\data{No data were generated or analyzed in the presented research.}

\end{document}